\documentclass[graybox]{SNmult}

\usepackage{type1cm}        
\usepackage{makeidx}         
\usepackage{graphicx}        
\usepackage{multicol}        
\usepackage[bottom]{footmisc}

\usepackage{threeparttable}
\usepackage{newtxtext}       %
\usepackage{rotating}       %
\usepackage{pdflscape}
\usepackage{newtxmath}       
\usepackage{booktabs}
\usepackage{pifont}
\usepackage[T1]{fontenc}

\makeindex             

\begin{document}

\title*{Tidal Disruption Events as Probes of Black Hole Accretion Physics and Demographics}
\titlerunning{Tidal Disruption Events} 
\author{Yuhan Yao\orcidID{0000-0001-6747-8509} and \\
Andrew Mummery and \\
Xiaoshan Huang\orcidID{0000-0003-2868-489X} and \\
Muryel Guolo\orcidID{0000-0002-5063-0751} and \\
Sjoert van Velzen\orcidID{0000-0002-3859-8074} and \\
Lixin Dai\orcidID{0000-0002-9589-5235}}
\authorrunning{Y. Yao et al.}
\institute{
Yuhan Yao \at Kavli Institute for Astronomy and Astrophysics, and Department of Astronomy, School of Physics, Peking University, Beijing 100871, China \email{yyao@pku.edu.cn}
\and Andrew Mummery \at School of Natural Sciences, Institute for Advanced Study, 1 Einstein Drive, Princeton, NJ 08540, USA
\and Xiaoshan Huang \at TAPIR, Mailcode 350-17, California Institute of Technology, Pasadena, CA 91125, USA
\and Muryel Guolo \at School of Natural Sciences, Institute for Advanced Study, 1 Einstein Drive, Princeton, NJ 08540, USA
\and Sjoert van Velzen \at Leiden Observatory, Leiden University, Postbus 9513, NL-2300 RA Leiden,
the Netherlands
\and Lixin Dai \at Department of Physics \& The Hong Kong Institute for Astronomy and Astrophysics, The University of Hong Kong, Pokfulam Road, Hong Kong, \email{lixindai@hku.hk}
}

%
%
\maketitle

\abstract*{Tidal disruption events (TDEs) have been shown to be powerful probes of massive black hole demographics and accretion physics. In this review, we first give an overview of TDE theory and multi-wavelength observations across the electromagnetic spectrum, focusing on results from large samples by wide-field time-domain surveys. 
While early-time disk assembly mechanisms (stream self-intersection, nozzle shocks) remain debated, late-time observations unequivocally confirm disk formation. We summarize theories for time-dependent disk models, which successfully predict and explain the X-ray spectral shape and evolution, UV plateau emission and its scaling with black hole mass. 
We combine the observed TDE rates with theoretical loss-cone calculations, presenting evidence that $10^5$--$10^6\,M_\odot$ black holes are abundant in galaxy nuclei. 
We summarize the current sample of off-nuclear TDEs and outline their implications for the formation and evolution of intermediate-mass black holes. 
We conclude by highlighting open questions and prospects for future missions.}

\abstract{Tidal disruption events (TDEs) have been shown to be powerful probes of massive black hole demographics and accretion physics. In this review, we first give an overview of TDE theory and multi-wavelength observations across the electromagnetic spectrum, focusing on results from large samples by wide-field time-domain surveys. 
While early-time disk assembly mechanisms (stream self-intersection, nozzle shocks) remain debated, late-time observations unequivocally confirm disk formation. We summarize theories for time-dependent disk models, which successfully predict and explain the X-ray spectral shape and evolution, UV plateau emission and its scaling with black hole mass. 
We combine the observed TDE rates with theoretical loss-cone calculations, presenting evidence that $10^5$--$10^6\,M_\odot$ black holes are abundant in galaxy nuclei. 
We summarize the current sample of off-nuclear TDEs and outline their implications for the formation and evolution of intermediate-mass black holes. 
We conclude by highlighting open questions and prospects for future missions.}

\section{Introduction}
\label{sec:intro}

Tidal disruption events (TDEs) occur when a star passes sufficiently close to a massive black hole (MBH) that it is torn apart by tidal forces. First theoretically proposed half a century ago \cite{Hills1975, Rees1988}, TDEs were predicted to produce luminous flares as the stellar debris circularizes and accretes onto the MBH. Thanks to the advent of wide-field time-domain surveys, the last decade has witnessed a surge in the discovery rate of TDEs, transforming them from rare curiosities into a powerful probe of MBH demographics and accretion physics.

This chapter reviews recent observational and theoretical progress in TDE research, with an emphasis on connections to other repeating nuclear transients. We begin in \S\ref{sec:intro} with an overview of the basics of TDE theory and multi-wavelength observations. We then focus on two key applications where TDEs provide unique insights.
In \S\ref{sec:disk}, we examine how TDEs serve as laboratories for studying accretion disk formation and evolution. Late-time disk evolution is particularly important given the discovery of quasi-periodic eruptions (QPEs) emerging during this phase in several TDEs. 
In \S\ref{sec:host_bh}, we review how TDEs probe MBH demographics. Understanding TDE rates is crucial for predicting the rates of other phenomena driven by dynamical processes in dense stellar environments. 
We conclude in \S\ref{sec:future} with a summary of open questions and future directions.

\subsection{General Theory}

A star of mass $M_\ast$ and radius $R_\ast$ approaching a MBH of mass $M_{\bullet}$ is disrupted when the tidal force from the MBH exceeds the star's self-gravity. Balancing the tidal force with the self-gravity near the surface of the star, the characteristic scale of the tidal radius is  $r_{\rm T} = R_\ast (M_\bullet / M_\ast)^{1/3}$.
In the classic picture, after passing through $r_{\rm T}$, the specific orbital energy of the debris streams is ‘frozen in’ \cite{Stone2013}, and one can show that the fall-back timescale of the most bound debris is 
\begin{align}
    t_{\rm fb} =41\,{\rm d}  \left ( \frac{M_\bullet}{10^6\,M_\odot}\right)^{1/2} \left(\frac{M_\ast}{M_\odot} \right)^{-1} \left(\frac{R_\ast}{R_\odot} \right)^{3/2}.\label{eq:tfb}
\end{align}
If the tidal radius is within the black hole’s event horizon, no observable flare is produced. As the tidal radius grows as $M_\bullet^{1/3}$ and the horizon as $M_\bullet$, TDEs are expected only from MBHs with masses below a characteristic scale $M_{\bullet} < M_{\rm Hills}$ \cite{Hills1975}. The exact value of $M_{\rm Hills}$ depends on the mean density of the disrupted star, the black hole spin $a_{\bullet}$, and the star’s orbit with respect to the black hole’s spin axis \cite{Kesden2012, Huang2024_spin, Mummery2024_spin}. For a Sun-like star and a non-spinning MBH, $M_{\rm Hills} = 9.0\times 10^7\,M_\odot$, but this scale can be increased by an order of magnitude for maximally rotating BHs.

The initial behavior of a TDE is fundamentally determined by the penetration depth of the stellar orbit relative to the MBH's tidal radius (i.e., the penetration factor $\beta \equiv r_{\rm T}/ r_{\rm p}$), coupled with the details of the star's internal structure. These factors determine whether the disruption is ``partial'' or ``full'' \cite{Guillochon2013}. A full TDE is a singular disruption where tidal forces overwhelm the star's self-gravity, completely destroying the star. In such cases, the initial mass fallback rate depends on the structure of the star, whereas at later stages it scales as $\propto t^{-5/3}$ \cite{Phinney1989, Evans1989, Lodato2009}. In contrast, when $\beta$ is sufficiently small, only the outer layers of the star are stripped by tidal forces, leaving a surviving stellar core \cite{Guillochon2013}. 
In such partial TDEs, the late-time mass fallback rate scales as $\propto t^{-9/4}$ \cite{Coughlin2019, Miles2020}. Under specific conditions, this core can lose sufficient orbital energy to become bound to the MBH, potentially producing a series of repeating, less luminous outbursts with each subsequent pericenter passage \cite{Ryu20, Chen24}. 

It is important to note, however, that repeating partial TDEs are not the only route to repetitive flares. A star may also be placed on a very tight, short-period orbit around the MBH prior to any mass loss, for instance via the tidal breakup of a binary or through dynamical friction and gas drag in an AGN disk \cite{Hills88, Macleod20}. In such cases, the star can end up on a bound orbit that brings it close to the MBH, potentially with moderate or low eccentricity. The resulting debris fallback pattern, luminosity evolution, and emission properties may differ significantly from those produced by a partial TDE following an initially highly eccentric orbit with substantial orbital energy loss \cite{Dai13a, Dai13b, Hayasaki13}.
The details of such repeated nuclear transients are examined in a dedicated chapter in this book.

TDEs are not unbiased probes of the MBH population. Their occurrence depends on the rate at which stars in a galaxy are scattered into the loss cone --- the region of phase space where stellar angular momentum falls below the critical threshold, $J_{\rm LC} \equiv \sqrt{2GM_{\bullet}r_{\rm T}}$, and a disruption occurs. The most common angular momentum diffusion process is collisional two-body relaxation, where stars in the vicinity of an MBH deflect each other’s orbits, allowing a small number of them to reach the loss cone.
The flux of such stellar scattering is calculated to be a sharply peaked function of specific orbital energy \cite{Magorrian1999}, and most of the TDEs are channeled by highly eccentric orbits at larger distances near the MBH’s sphere of influence, $R_{\rm infl}\equiv GM_{\bullet}/\sigma_\ast^2$, where $\sigma_\ast$ is the stellar velocity dispersion. Early studies of loss-cone dynamics \cite{Magorrian1999, Wang2004, Merritt2013, Stone2016} show that the loss-cone rate $\Gamma_{\rm LC}$ is likely only a weak function of $M_{\bullet}$ (but see \S\ref{sec:host_bh} for recent developments).

\subsection{Observational Landscape}

The pre-2020 landscape of TDE observations has been reviewed elsewhere \cite{Alexander2020, vanVelzen2020, Saxton2020, vanVelzen2021_review, Gezari2021}. Over the past six years, thanks to wide-field time domain surveys, significant progress has been made in understanding TDE properties, volumetric rates, and luminosity functions (LFs). Below, we provide an overview of what we have learned in different bands.

\subsubsection{X-ray Emission in TDEs} \label{subsubsec:xray}

The vast majority of TDEs with X-ray detections exhibit thermally dominated soft X-ray spectra, with the X-rays being consistent with originating from the inner regions of the newly formed accretion flow \cite{Saxton2020, Mummery2020_14li, Mummery2023_xray, Guolo2024}. Their X-ray spectra are strikingly different from the X-ray spectra of active galactic nuclei (AGN), which are usually dominated by a power-law spectrum produced by non-thermal hard X-ray emission. The X-ray spectra of TDEs are reminiscent of the soft-state of X-ray binaries (XRBs), and indeed thermal disk models provide a good description of both systems in the relevant parameter regimes. 

In TDEs, non-thermal hard X-ray emission is expected under a few conditions: 
(1) when the TDE launches an on-axis relativistic jet, where X-rays are powered by internal energy dissipation (via synchrotron or synchrotron self-Compton processes \cite{Pasham2023, Yao2024_22cmc}) within the collimated jet; 
(2) when a compact, magnetically dominated corona forms, in which thermal disk photons are inverse Compton scattered to higher energies \cite{Yao2022, Guolo2024, Ho2025, Yao2026}. When present, TDE coronae exhibit softer X-ray spectral slope with power-law index of $2\lesssim \Gamma\lesssim 4$ \cite{Guolo2024, Chakraborty2026} compared to AGN corona with $1.5\lesssim \Gamma\lesssim 2$ \cite{Ricci2017} (see \S\ref{subsec:state_transition}); 
(3) via bulk Comptonization in shocks, where photons are upscattered by electrons with non-uniform subrelativistic bulk motions \cite{Blandford1981, Huang2026_disk_formation}. 
Even when TDEs develop a hard component at late times, it remains observationally distinct from those seen in AGN \cite{Chakraborty2026}, suggesting either a different electron temperature or coronal optical depth.

Before 2020, the discovery rate of TDEs in the X-ray band was roughly one per year. This changed dramatically between December 2019 and February 2022, when the eROSITA telescope (\cite{Predehl2021}) onboard the Spektrum-Roentgen-Gamma (SRG; \cite{Sunyaev2021}) mission was in operation. Each eROSITA all-sky survey (eRASS) takes 6 months to complete. The eROSITA TDE searches are conducted independently by two consortia --- eROSITA-RU, covering the eastern Galactic hemisphere, and eROSITA-DE, covering the western hemisphere. Detailed studies of individual eROSITA events have revealed remarkable diversity, including repeating nuclear transients consistent with partial disruptions \cite{Liu2023_pTDE} and TDEs exhibiting novel (or atypical) properties \cite{Malyali2021, Malyali2023, Homan2023, Malyali2024}.

\begin{figure}
    \centering
    \includegraphics[width=\textwidth]{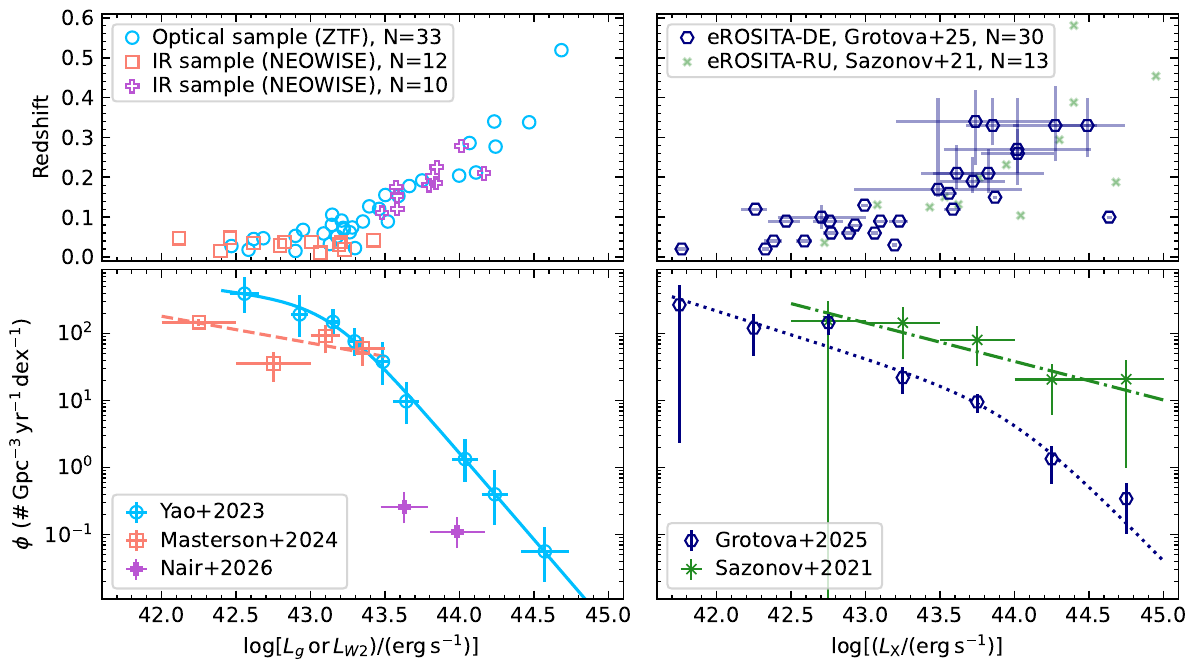}
    \caption{Top: redshift vs. peak luminosity of TDE samples systematically selected in different bands. Bottom: TDE luminosity functions in the X-ray (0.2--6\,keV; \cite{Grotova2025}), optical ($g$-band; \cite{Yao2023}), and infrared (4.6$\mu$m; \cite{Masterson2024, Nair2026}). Broken power-law fits are shown for the ZTF and eROSITA-DE samples, and single power-law fits for the low-$z$ IR and eROSITA-RU samples. We note that the high-$L_{\rm X}$ end of the Sazonov et al. LF is probably overestimated. }
    \label{fig:lum_func}
\end{figure}

Both eROSITA consortia have released large TDE samples. Sazonov et al. (eROSITA-RU; \cite{Sazonov2021}) presented 13 TDEs undetected in eRASS1 that appeared in eRASS2 with fluxes exceeding the eRASS1 upper limits by more than a factor of ten. This sample was recently expanded by Zhang et al. \cite{Zhang2026_eRO} to 52 events identified across the first four complete surveys and the partial fifth survey, with host galaxies characterized through Keck optical spectroscopy. Grotova et al. (eROSITA-DE; \cite{Grotova2025}) selected for X-ray variability amplitudes greater than a factor of four between eRASS1 and eRASS2, presenting a sample of 31 events. 
Together, these studies established several key results. 

First, the volumetric rate of X-ray TDEs above peak luminosities of $L_{\rm X}>10^{42.5}\,{\rm erg\,s^{-1}}$ is $\approx\!10^2 \,{\rm Gpc^{-3}\,yr^{-1}}$, comparable to early estimates from ROSAT-selected candidates \cite{Donley2002}. Integrating the best-fit LFs (see Figure~\ref{fig:lum_func}, lower right panel) from these studies yields values a factor of two higher and lower than this estimate, respectively. The high-$L_{\rm X}$ end of the Sazonov et al. LF is subject to substantial small-number uncertainties and may overestimate the rate. Relative to the 13-object Sazonov et al. sample, the Zhang et al. sample contains 5, 6, 2, 3, and 1 times as many objects in successive 0.5-dex luminosity bins spanning $\log(L_{\rm X}/{\rm erg\,s^{-1}})=42.5$--45.0, ordered from lowest to highest luminosity. The additional objects therefore predominantly populate the lower-luminosity bins. 
Although the nonuniform selection of the Zhang et al. sample precludes a quantitative LF measurement, this pattern is qualitatively consistent with a steepening at high luminosities, as found by Grotova et al. The rate suppression at high luminosity was also found in heterogeneous follow up of optically selected TDEs \cite{Guolo2024}.

Second, similar to optically selected TDEs, X-ray-selected TDE hosts span stellar masses of $10^{9.3}\lesssim (M_{\rm gal}/M_\odot)\lesssim 10^{11.5}$, with moderate rate enhancements in green valley and quiescent Balmer-strong galaxies. Finally, the majority of X-ray-selected TDEs are intrinsically X-ray-bright, with peak luminosity ratios  $L_{\rm opt, peak}/L_{\rm X, peak}<1$. For events with detected optical flares, the X-ray peak is generally close to or delayed relative to the optical peak.

Recently, the Einstein Probe (EP; \cite{Yuan2025}) satellite, launched in January 2024, has begun contributing to X-ray TDE discoveries. 
While its slightly harder energy band (0.5--4\,keV) compared to eROSITA and lower sensitivity make it less efficient in detecting the thermal TDE population, the large field of view ($3600 \,\mathrm{deg}^2$) enables the discovery of brighter and less common events close to peak. As a result, despite having found only a few TDE candidates (e.g., \cite{Jin2025, Li2026_EP250702a}), all belong to previously missed or rare classes of TDEs. In \S\ref{subsec:off_nuclear}, we place the first EP-discovered TDE, EP240222a, in the context of off-nuclear TDEs.

\subsubsection{Optical/UV Emission in TDEs}

\begin{figure}
    \sidecaption
    \includegraphics[width=8.0cm]{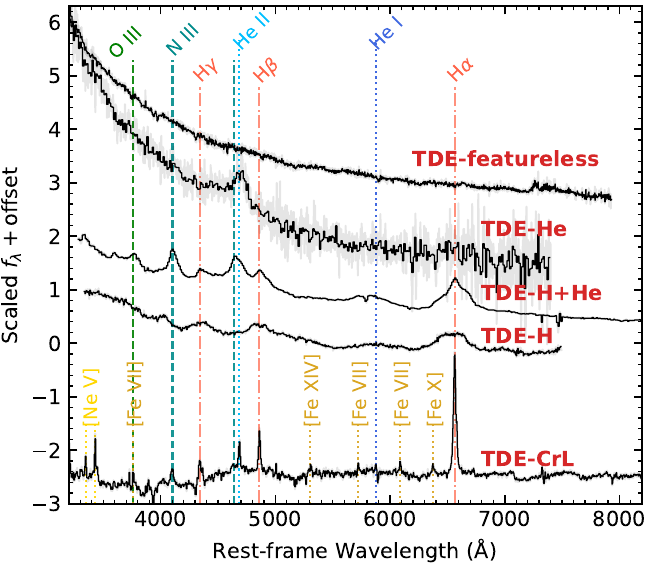}
    \caption{
    Optical spectra of different TDE spectroscopic subtypes. The top four spectra, ordered from top to bottom, are the host-subtracted data of TDE\,2021yzv \cite{Yao2023}, PS1-10jh \cite{Gezari2012, Charalampopoulos2022}, TDE\,2018dyb \cite{Leloudas2019}, and TDE\,2018zr \cite{Hung2019_18zr}. The last spectrum is obtained at +19\,d after optical peak of TDE\,2018dyk and is not host-subtracted \cite{Clark2025}. }
    \label{fig:tde_opt_spec}
\end{figure}

Optical time-domain surveys empirically identify TDEs as transients that exhibit blue colors throughout both the rise and decline of their light curves, with minimal color evolution \cite{vanVelzen2011, vanVelzen2021, Hammerstein2023, Yao2023}. The primary source of photometric contamination is supernovae (SNe), particularly those powered by circumstellar interaction. 
Spectroscopic observations are therefore essential to confirm the TDE classification. 
TDE spectra commonly exhibit broad ($\sim 10^3$--$10^4\,{\rm km\,s^{-1}}$) emission lines of hydrogen, helium, and Bowen fluorescence transitions. 
Based on these spectroscopic features, van Velzen et al. (2021) proposed three subtypes: TDE-H, TDE-H+He, and TDE-He (Figure~\ref{fig:tde_opt_spec}) \cite{vanVelzen2021}. 
Some events have been observed to change spectral subtypes over time (e.g., \cite{Nicholl2019, Charalampopoulos2022}). In contrast, interaction-powered SNe show emission lines with lower ionization states and narrower velocity widths. 

TDE sample studies have shown that the H$\alpha$ line luminosity in TDEs is correlated with optical photosphere size \cite{Hinkle2020, vanVelzen2021, Nicholl2022, Charalampopoulos2022}, consistent with predictions of electron scattering in optically thick material \cite{Roth2016}. 
Doppler shifts due to bulk gas motion or rotational broadening in an accretion disk have also been suggested for individual events or during early phases \cite{Roth2016, Roth2018, Nicholl2020, Short2020, Parkinson2022, Price2024}. The physical origin of the peak UV/optical emission in TDEs remains debated and is further discussed in \S\ref{subsec:disk_formation}.

Several recent studies reveal that the UV and optical light curves on timescales longer than hundreds of days after disruption probe physics different from those near the peak of the light curve. At 1--10\,yr after discovery, almost all TDEs exhibit significant flattening of their light curves \cite{Cannizzo1990, vanVelzen2019_late_uv, Mummery2020_14li, Mummery2024_fundamental_scaling_relation, Alush2026_plateau}. It was demonstrated that this late-time ``plateau'' phase can be explained by direct emission from an accretion flow \cite{vanVelzen2019_late_uv,Mummery2020_14li, Mummery2024_fundamental_scaling_relation} (see \S\ref{subsubsec:thin_disk}).

\begin{figure}
    \sidecaption
    \includegraphics[width=8.0cm]{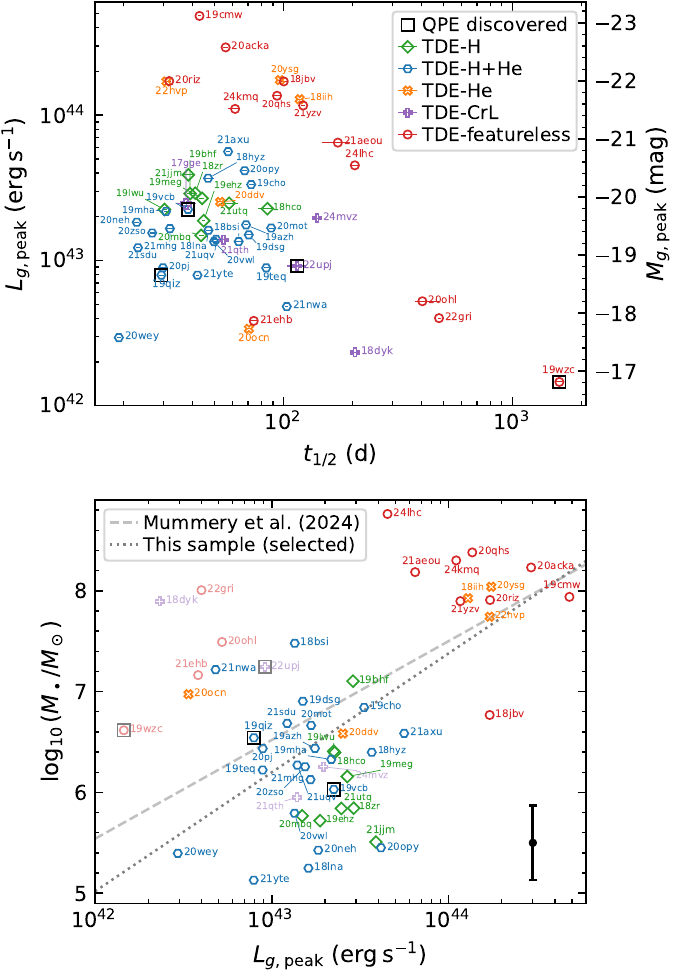}
    \caption{
    \textit{Top}: Nuclear TDEs in the phase space of peak rest-frame $g$-band luminosity and total duration above half-maximum light ($t_{1/2}$), color-coded by their spectral subtypes around maximum light. 
    The four TDEs with QPEs discovered are highlighted with black squares (see \S\ref{subsec:connection}).
    \textit{Bottom}: Black hole mass (as inferred from host-scaling relations) versus $L_{g, \rm peak}$.
    The dashed (Eq.~\ref{eq:Mbh_Lgpeak_M24}) and dotted (Eq.~\ref{eq:Mbh_Lgpeak_thiswork}) lines are discussed in \S\ref{subsubsec:Mbh_opt_peak}. }
    \label{fig:Mgpeak_thalf}
\end{figure}

A growing number of blue nuclear transients with no discernible broad lines in their optical spectra have been discovered. Using the Zwicky Transient Facility (ZTF), Hammerstein et al. (2023) identified four nuclear transients characterized by hot, blue continua without detectable spectral features, which they classified as ``TDE-featureless'' \cite{Hammerstein2023}. The low star-formation rates of their host galaxies \cite{Hammerstein2023}, together with the absence of nebular-phase optical spectra \cite{Yao2023}, argue against a SN origin for these events. 
Compared with the majority of broad-line TDEs, the TDE-featureless class are hosted by higher-mass MBHs with $10^7\,M_\odot\lesssim M_{\rm BH}\lesssim 10^8\,M_\odot$ \cite{Hammerstein2023, Yao2026}, and they tend to be either overluminous ($M_{g, \rm peak} \lesssim -21$) or subluminous ($M_{g, \rm peak} \gtrsim -18$), see Figure~\ref{fig:Mgpeak_thalf}. 
HST UV spectra of three subluminous featureless TDEs (2019wzc, 2021ehb, 2022gri) have been obtained, showing that their UV spectra are also devoid of any broad lines \cite{Zhu2025_Ansky}. 
Line suppression has been investigated using 1D radiative transfer calculations, which show that featureless spectra can be attributed to either high ionization state or high velocity (i.e., faster outflows which can lead to larger Doppler widths that ultimately smear out the lines) \cite{Aspegren2026}. 
Recently, Thomsen et al. (2026) show that the ionization state could be controlled by the ratio of injected luminosity to envelope mass. Differences in ionization level may naturally account for the observed spectroscopic diversity, with decreasing ionization favoring featureless, He-dominated, Bowen-dominated, and H-dominated spectra, respectively \cite{Thomsen2026}.

Several events exhibit double-peaked emission lines, particularly in H$\alpha$. The prototypical example is TDE~2018hyz, which presented the first unambiguous case of resolved double-peaked Balmer emission in a TDE \cite{Hung2020}. The distinct line profile can be well-modeled by a low-eccentricity small accretion disk, suggesting that disk formation and circularization occur promptly after the most-bound debris returns to pericenter. More broadly, spectroscopic surveys of TDEs have found that TDEs with double-peaked H$\alpha$ line profiles are preferentially associated with X-ray emission, supporting the proposal that these events are viewed from small to intermediate angles \cite{Charalampopoulos2022}.

Around 10\% of TDEs are associated with prominent high-ionization coronal lines (TDE-CrL; \cite{Callow2024, Callow2025}). First discovered as extreme coronal line emitters in the SDSS spectroscopic surveys \cite{Komossa2008, Wang2011, Wang2012, Yang2013}, they are considered the transient light echoes of TDEs, where extreme UV and soft X-ray flux photoionize gas located well beyond the immediate disruption region, producing both high-ionization coronal lines and reprocessed mid-infrared (MIR) emission \cite{Clark2024, Hinkle2024_CrL_TDE, Mummery2025_CrL}. This picture has been further confirmed by the identification of coronal lines in multiple optically selected TDEs, either during the optical peak \cite{Newsome2024}, during the optical decline \cite{Onori2022,Neustadt2020,Clark2025,Shitrit2024}, or years later \cite{Wang2024_18gn,Short2023_19qiz,Somalwar2025_20vdq}.

In Figure~\ref{fig:Mgpeak_thalf}, we show the distribution of TDEs on the peak rest-frame $g$-band luminosity vs. duration diagram, and on the black hole mass vs. luminosity diagrams. 
We use the ZTF TDE samples \cite{vanVelzen2021, Hammerstein2023, Yao2023, Yao2025_radio, Yao2026}, with additional events in the TDE-CrL \cite{Onori2022, Newsome2024, Shitrit2024, Clark2025} and TDE-featureless \cite{Zhu2025_Ansky} subtypes from the literature. 
The black hole masses are estimated using host galaxy scaling relations ($M_{\bullet}$--$\sigma_\ast$ or $M_{\bullet}$--$M_{\rm gal}$; see \S\ref{subsubsec:Mbh_nuclei_scaling_relation}). 
We highlight that the peak luminosities of TDEs span a wide range, $-23<M_{g, \rm peak}<-17$, and their evolution timescale also spans a wide range. 
The peak optical luminosity generally increases as a function of $M_\bullet$ (albeit with moderate scatter), and this goes against the naive assumption that luminosity tracks the mass fall-back rate with a constant efficiency \cite{Mummery2026_calorimetry}, which would scale like $L\sim M_\ast/t_{\rm fb} \sim M_\bullet^{-1/2}$.

The TDE rate drop for high-mass MBHs due to event horizon suppression (EHS; the Hills mass effect discussed earlier) was first verified by van Velzen (2018), using a sample of 13 TDEs selected by five optical surveys \cite{vanVelzen2018}.
Yao et al. (2023; hereafter Y23) constructed a sample of 33 ZTF nuclear TDEs with peak $g$-band magnitude $\lesssim 19$, homogeneously identified over three years. The study derived the TDE peak rest-frame $g$-band luminosity function (Figure~\ref{fig:lum_func}, left panel) and found that the observed TDE rate declines sharply at $M_{\bullet}>{\rm few}\times 10^7\,M_\odot$ \cite{Yao2023}, further confirming the EHS effect. We discuss the optical TDE rate as a function of black hole mass in \S\ref{subsec:GammaLC_ftde}. 

Finally, we note that there are nuclear transients whose observational properties do not fit within the known TDE, AGN, or SNe types, and are collectively referred to as ambiguous nuclear transients (ANTs; \cite{Graham2017, Trakhtenbrot2019, Neustadt2020, Frederick2021, Hinkle2024_ANT_MIR, Wiseman2025}). They generally exhibit peak luminosities of $-26<M_{g, \rm peak}<-20$, with the most luminous of them ($M_{g, \rm peak}\lesssim -24$) recently termed as extreme nuclear transients (ENTs; \cite{Hinkle2025_ENT, Graham2026}). ANTs generally evolve slower than known TDEs, are accompanied by MIR flares indicative of circumnuclear dust, show some sign of pre-existing AGN activities, and exhibit emission lines with higher equivalent width than typical TDEs. Possible natures include TDEs in pre-existing AGN disks \cite{Chan2019}, tidal disruption of a very massive star \cite{Subrayan2023} or a gas cloud \cite{Wiseman2023}, sudden changes in AGN accretion rates \cite{Trakhtenbrot2019}, or a combination of them. 

\subsubsection{IR Emission in TDEs}

Due to their high black body temperature, most optically-selected TDEs remain undetected at near-IR wavelengths (1--2 $\mu$m) because these wavelengths are far into the Rayleigh-Jeans tail of the spectral energy distribution (SED), i.e., the emission is suppressed by a $F_{\nu}\propto\nu^2$ factor. However, free-free absorption in a dense ``reprocessing envelope" can lead to a less blue spectrum, scaling as $F_{\nu} \propto \nu^{(6-4n)/(2-3n)}$, where $n$ is the density power-law index \cite{Roth2020, LuBonnerot2020}. For density profiles of $n\gtrsim 2$, the spectral slope is $F_\nu \propto \nu^{\gtrsim 0.5}$. As such, reprocessing can lead to a near-IR excess above the extrapolation from the optical/UV blackbody spectrum. Indeed, this excess has recently been discovered for the optically-selected TDEs\,2019azh \cite{Reynolds2026} and 2025abcr \cite{Patra2026}.

The IR emission due to free-free absorption fades on the same timescale as the optical emission. However, a long lived echo can also be detected at mid-IR wavelengths (2--10 $\mu$m) when the TDE emission is reprocessed by nuclear dust, see \cite{vanVelzen2021_review} for a review. 
Recent developments include the construction of IR-selected TDE samples based on NEOWISE difference photometry for nearby galaxies \cite{Masterson2024, Nair2026}, and an all-sky catalog of 823 dust echo-like IR flares \cite{Necker2025}. The rate of these IR-selected flares is about a factor 3 lower compared to the optical TDE rate at a similar luminosity (Fig~\ref{fig:lum_func}), which has been used to imply a similar origin for optically-selected TDEs and IR-selected TDE candidates without optical counterparts. An agreement of the rates at these two wavelengths is not expected a priori because IR-bright TDEs require a relatively high covering factor of circumnuclear dust, while this same dust will shield the optical emission. Contrary to obscured and unobscured AGN, which are seen in roughly equal numbers and can be unified via the existence of a dusty torus with a 50\% covering factor \cite{Netzer2015}, dust echoes from optically-selected (i.e., unobscured) TDEs typically show very low dust covering factors of $\sim 1$\% \cite{vanVelzen2016, Jiang2021, vanVelzen2021_review}.

Four of the low-redshift IR-selected TDEs from Masterson et al. have been observed with JWST mid-IR spectroscopy \cite{Masterson2025A}. These spectra reveal emission from silicate dust that is much more prominent compared to JWST observations of AGN, implying a different geometry of the dust for dormant galactic nuclei compared to active nuclei. Thanks to the high angular resolution of the JWST observations, the location of the high ionization lines (in particular [Ne VI]) could be restricted to the nucleus of the galaxy, within $\approx 0.4$~kpc \cite{Masterson2025A}. This implies that, unlike some TDEs with extended low-energy emission lines \cite{Prieto2016}, these lines are powered by a recent injection of high energy photons from accretion onto the central MBH \cite{Mummery2025_CrL}.

\subsubsection{Radio Emission in TDEs} \label{subsubsec:radio}

Radio emission from TDEs is primarily powered by relativistic jets or the interaction of a sub-relativistic outflow with the circumnuclear environment. These outflows may be launched through several mechanisms suggested in the literature: circularization shocks, accretion-driven winds, or interactions between unbound debris and the circumnuclear medium (see \cite{Alexander2020} for a review). The relative importance of these mechanisms remains an active area of investigation. As the jet or outflow propagates through and decelerates in the ambient circumnuclear medium, synchrotron emission is generated from shock-accelerated electrons spiraling in magnetic fields. 

\begin{figure}[htbp!]
    \centering
    \includegraphics[width=0.9\columnwidth]{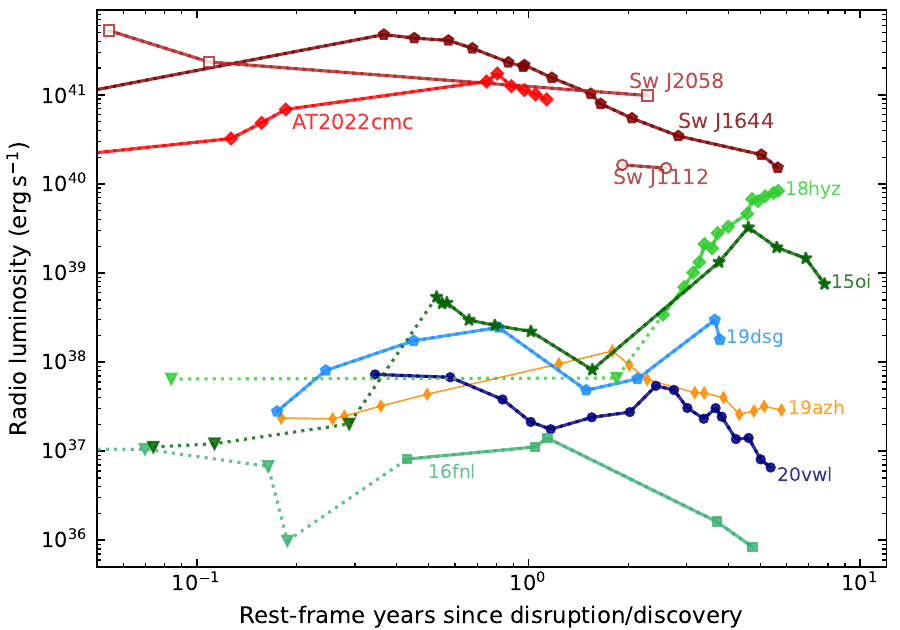}
    \caption{Radio ($\sim6$\,GHz) light curves of on-axis jetted TDEs (red lines) and other TDEs with comprehensive time-coverage in radio observations (from $<0.5$\,yr to $>3$\,yr). References: ASASSN-15oi \cite{Horesh2021, Hajela2025}, iPTF16fnl \cite{Alexander2020, Horesh2021, Cendes2024}, TDE\,2018hyz \cite{Cendes2022_18hyz, Cendes2026_18hyz}, 
    TDE\,2019azh \cite{Goodwin2022_19azh, Burn2025}, TDE\,2019dsg \cite{Cendes2021_19dsg, Cendes2024}, TDE\,2020vwl \cite{Goodwin2023_20vwl, Goodwin2025_20vwl, Mummery2026_20vwl}; Swift\,J1644+57 \cite{Zauderer2011, Zauderer2013, Eftekhari2018, Cendes2021_J1644}, Swift\,J2058+05 \cite{Cenko2012, Pasham2015, Brown2017_J1112}, Swift\,J1112-82 \cite{Brown2017_J1112}, and TDE\,2022cmc \cite{Andreoni2022, Rhodes2025}.  }
    \label{fig:radio_lc}
\end{figure}

In Figure~\ref{fig:radio_lc}, we show the radio light curves of TDEs with well-sampled observations from $<0.5$\,yr of discovery to $>3$\,yr afterward. A major surprise from radio follow-up of optically discovered TDEs is that late-rising radio emission on timescales of 1--6\,yr after discovery is more common than expected \cite{Horesh2021, Anumarlapudi2024, Cendes2024}. While delayed brightening in some events has been argued to also be consistent with an off-axis relativistic jet (e.g., TDE\,2018hyz \cite{Sfaradi2024_18hyz, Cendes2026_18hyz}), others show distinct multiple flares that indicate late-time mass or energy ejection (e.g., ASASSN-15oi \cite{Hajela2025}, TDE\,2020vwl \cite{Goodwin2025_20vwl, Mummery2026_20vwl}). The timing of these late-time outflows may coincide with the peak accretion rate or a disk state transition \cite{vanVelzen2011_radio, Horesh2021, Goodwin2025_20vwl, Alexander2026, Goodwin2026, Wu2026, Mummery2026_20vwl} (see \S\ref{subsec:state_transition}). 

A recent study of eROSITA-selected TDEs concludes that optically-selected and X-ray selected TDEs have similar radio luminosities \cite{Goodwin2025_eROSITA}. However, it appears that a larger fraction of optically selected TDE show late-rising radio flares \cite{Goodwin2025_eROSITA}, although the age of the eROSITA-selected TDEs is lower than the optical TDE population and the predicted launch time for delayed radio flares is expected to span a broad distribution \cite{Goodwin2026}. This could imply that many TDEs may launch radio outflows at or near peak X-ray luminosity and this peak can be significantly delayed relative to the time of the optical peak. 

Current blind radio surveys are only sensitive to luminous events with fluxes $f_\nu \gtrsim 0.5$\,mJy (at GHz frequencies), corresponding to $L\gtrsim 10^{38}\,{\rm erg\,s^{-1}}$ at a typical distance of 240\,Mpc, where event rates are measured to be low: $\sim 1\,{\rm Gpc^{-3}\,yr^{-1}}$ for jetted TDEs \cite{Dykaar2024} and $\sim 10\,{\rm Gpc^{-3}\,yr^{-1}}$ for TDEs with Newtonian or sub-relativistic outflows \cite{Anderson2020}. 

\subsection{Connections to Quasi-Periodic Eruptions} \label{subsec:connection}

QPEs are recurring, soft X-ray bursts with periods of hours to days, discovered from the nuclei of low-mass galaxies \cite{Miniutti2019_gsn, Giustini2020, Arcodia2021, Arcodia2024, Arcodia2025, Chakraborty2025_22upj, Baldini2026}. 
Their origin remains debated; proposed mechanisms include mass transfer from a star on an extreme-mass-ratio inspiral (EMRI) orbit \cite{King2020, Metzger2022_emri, Zhao2022, Wang2022_qpe, Krolik2022, Lu2023, Linial2023_mt}, EMRI encounters with the accretion disk \cite{Xian2021, Franchini2023, Linial2023_collision, Tagawa2023}, and disk instabilities \cite{Raj2021, Pan2022, Kaur2023, Sniegowska2023}.

It has long been thought, since the discovery of the first QPE source GSN 069 \cite{Miniutti2019_gsn}, that QPEs are somehow related to TDEs. This idea was largely motivated by the transient, decaying nature of the long-term emission in GSN 069 and its purely thermal X-ray spectrum --- features characteristic of TDEs but unlike those of long-lived AGN. 
The nuclear location of the source, host galaxy properties, and lack of previous strong AGN activity provided additional support for a TDE origin.
The link between QPEs and TDEs was further strengthened by discovery of QPE candidates in known TDEs \cite{Chakraborty2021, Quintin2023, Bykov2025, Baldini2026}, and unambiguously confirmed by the discovery of QPEs from the optically selected TDEs\,2019qiz \cite{Nicholl2024} and 2022upj \cite{Chakraborty2025_22upj}, a few years after the optical discovery of the TDEs. 
It was estimated that $9_{-5}^{+9}$\% of optical TDEs are followed by QPEs \cite{Chakraborty2025_22upj}. 
More recently, bright QPEs were discovered from the nuclear transient AT\,2019wzc/Ansky \cite{Hernandez-Garcia2025}. AT\,2019wzc shows peculiar properties compared to the bulk of the TDE population, whose nature (turn on AGN vs. TDE) remains debated \cite{SanchezSaez2024, Zhu2025_Ansky}.

For the remaining known QPE sources \cite{Giustini2020,Arcodia2021,Arcodia2024,Arcodia2025}, the association with a past TDE is less clear. Nevertheless, they share many properties with TDEs: (i) their `quiescent' X-ray spectra are indistinguishable from those of TDEs; (ii) like TDEs, they lack persistent or virialized broad-line regions and dust tori, which are ubiquitous in AGN; (iii) like TDEs, they are preferentially hosted by post-starburst galaxies \cite{Wevers2022} and galaxies with unusual extended narrow line regions associated with recently faded AGN \cite{Wevers2024_qpe}; and (iv) when UV data are available, their UV photometry \cite{Wevers2025} and spectroscopy \cite{Sheng2021} are consistent with the late-time ``plateau'' phase observed in TDEs (see \S\ref{subsubsec:thin_disk}).

\section{Disk Formation and Evolution}
\label{sec:disk}

Accretion disks in TDEs are not static structures --- they form, evolve, and transition through distinct physical regimes over timescales ranging from days to years after disruption. In this Section, we review how TDE disks form and the implications for their early emission (\S\ref{subsec:disk_formation}), and then discuss their subsequent evolution (\S\ref{subsec:disk_evolution}) and transitions between accretion states (\S\ref{subsec:state_transition}).

\subsection{Disk Formation} \label{subsec:disk_formation}

Loss cone theory predicts that most stars are disrupted on marginally bound, parabolic orbits, with pericenter distances comparable to their tidal radius $r_{\rm T}$. As the star passes through $r_{\rm T}$, tidal forces partially or completely unbind the star. About half of the stellar debris has positive energy and escapes the system, while the other half remains gravitationally bound to the massive black hole.

The stellar debris has a spread in orbital energy due to the star's internal structure. Therefore, the bound debris returns to the black hole on orbits with different eccentricities and periods, with an asymmetric spatial distribution. 
For the most bound debris, whose return timescale $t_{\rm fb}$ is given by Equation~\ref{eq:tfb}, the orbital eccentricity is estimated as \cite{Dai2015}:
\begin{equation}
    e_{\rm mb}=1-0.02\left(\frac{M_{*}}{M_{\odot}}\right)^{1/3}\left(\frac{M_{_\bullet}}{10^{6}M_{\odot}}\right)^{-1/3}\beta^{-1}.
\end{equation}
One can see that $e_{\rm mb}$ depends on the black-hole mass $M_{\bullet}$, stellar mass $M_{*}$ and the impact parameter $\beta$ which relates the pericenter radius to the tidal radius $\beta = r_T/r_p$.
Therefore, one should expect that the fallback rate and dynamics can differ significantly across TDEs with different parameters. Nonetheless, the initial orbital eccentricity is expected to be very close to 1, which means this highly eccentric debris needs to dissipate a significant amount of orbital energy to form a circular accretion disk. Therefore, understanding how TDE disks assemble is essentially the same as asking what physical mechanisms damp their eccentricity. This is a highly debated topic, and many questions remain open. 

\begin{figure}[htbp!]
    \centering
    \includegraphics[width=\linewidth]{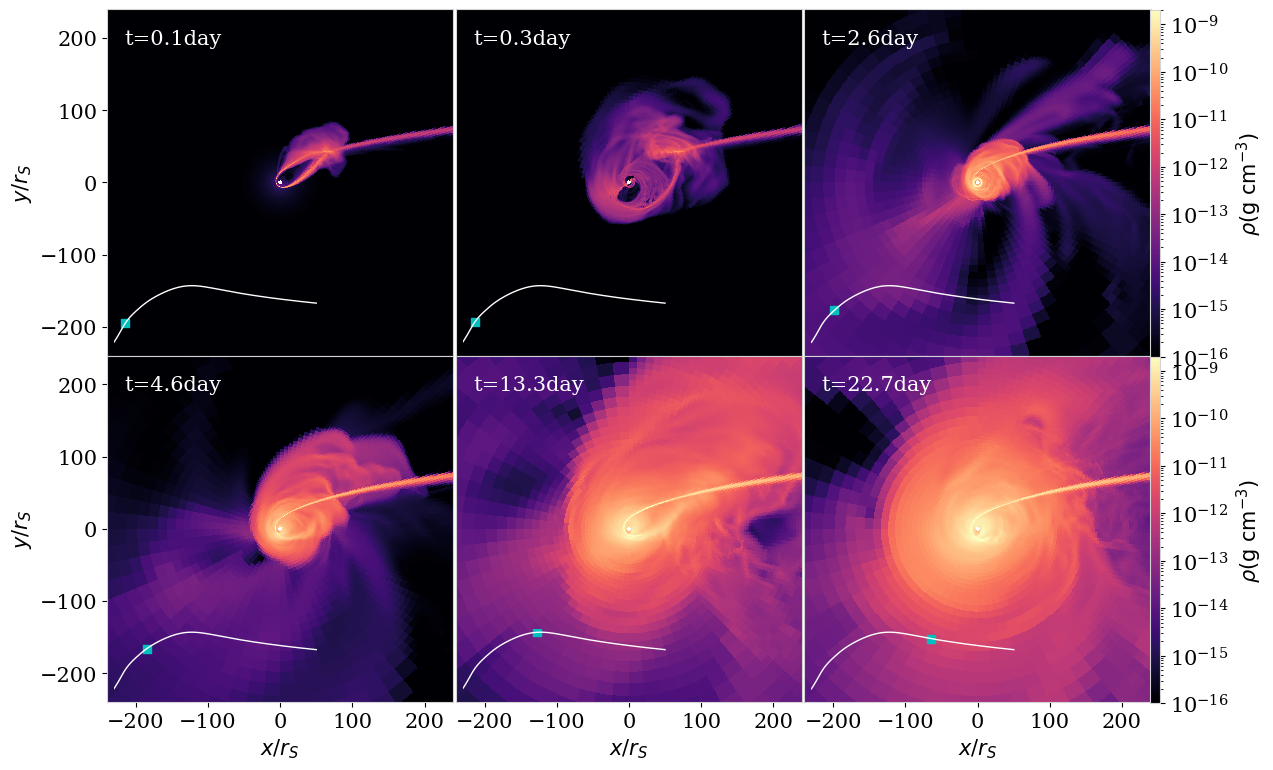}
    \caption{An example disk formation process for $M_{_\bullet}=3\times10^{6}M_{\odot}$ with an assumed solar-like star and impact parameter $\beta=1.73$ \cite{Huang2026_disk_formation}. In the first panel, the fallback and returning stream collide with each other due to strong apsidal precession given the relatively high $M_{_\bullet}$ and $\beta$. Such stream self-intersection is one of the earliest dissipation processes. The accretion flow remains eccentric and asymmetric, until the last panel, the inner $\sim40r_{g}$ becomes rotationally supported and overall eccentricity drops. In each panel, the time indicates the time since stream self-intersection, the inset plot shows the shape of mass fallback rate, the blue marker indicates the current time. }
    \label{fig:disk_formation_density_series}
\end{figure}

Several physical processes have been proposed to facilitate the circularization of highly eccentric TDE debris streams. 
The most prominent and best-studied mechanism is the debris stream self-intersection \cite{Rees1988, kochanek1994aftermath, Shiokawa2015, Piran2015}, where the inbound and outbound debris streams intersect following their first pericenter passage due to general relativistic apsidal precession \cite{Hayasaki13, Bonnerot2016, Jiang2016, LuBonnerot2020, Huang2023}. 
Figure~\ref{fig:disk_formation_density_series} shows an example of the disk formation process following a relatively strong stream self-intersection. This collision dissipates orbital energy through shocks, enabling the debris to circularize. 
For a spin-less black hole and canonical impact parameters $\beta\sim1$, when the mass is $M_\bullet \sim 10^7 M_\odot$, the streams intersect around $10^{1-2}r_{g}$ from the black hole, the post-collision gas accumulates near the black hole. However, for canonical TDEs with $M_\bullet \sim 10^6 M_\odot$, the streams intersect far from the black hole around $10^{2-3}r_{g}$. The post-shock gas arrives at the black hole on the free-fall timescale, so disk formation is expected to be significantly delayed \cite{Dai2015, Wong2022}. 
These theoretical studies have led to the proposal that the optical emission observed in TDEs could be partially powered by the disk formation process \cite{Piran2015}.  

A second key circularization mechanism is the ``nozzle shock'', which occurs as the highly supersonic debris stream converges and compresses near the orbital pericenter. 
Here, strong gravitational focusing creates a natural ``nozzle'', converting bulk orbital kinetic energy into thermal energy through a shock. The efficiency of this process remains an active debate. 
Early hydrodynamic simulations suggested the nozzle shock is highly inefficient in TDEs \cite{kochanek1994aftermath, Guillochon2014}. 
In contrast, recent simulations incorporating more accurate radiative transfer and recombination energy indicate that this mechanism could substantially expand stream width after pericenter passage, facilitating rapid disk circularization \cite{Steinberg2024, Andalman2026Resolving}. 
However, the stream vertical compression of the nozzle shock can be sensitive to spatial or mass resolution. Such numerical dissipation can artificially expand the stream, which may contribute significantly to the stream spread after pericenter passage when numerical convergence is not reached \cite{Bonnerot2022nozzle,Huang2024, Kubli2026resolving, Hu2026Converged, nixon2026origin}. 
The consequences for the longer-term evolution remain under investigation; some simulations suggest that the subsequent flow is only moderately affected by an initially under-resolved nozzle shock  \cite{Steinberg2024, Martire2026}. 

The various shocks discussed above are often associated with pre-peak optical emission. The nozzle shock has been discussed as the transient first light in TDE in earlier literature. Following the nozzle shock, the stream self-intersection might power the rise of the optical light curve. For canonical TDEs with $M_\bullet \sim 10^6 M_\odot$, the stream velocity during self-intersection is on the order of $v\sim0.01c$ around $10^{2-3}r_{g}$. The self intersection shock itself is expected to produce optical emission, and the large collision radius corresponds to the photosphere size inferred from optical-UV observations \cite{Piran2015, Ryu2023}. For a higher mass $M_\bullet \sim 10^7 M_\odot$ black hole or higher $\beta$ events for $M_\bullet \sim 10^6 M_\odot$ black hole, the stream velocity is on the order of $v\sim0.1c$ during the self intersection. 
The post-collision gas is heated to a soft X-ray temperature around $T\sim10^{5-6}$K. 
Meanwhile, the collision also launches prominent optically-thick outflow that reprocesses the photons into optical band. The expanding reprocessing layer pushes the photosphere beyond the circularization radius, and the emerging radiation flux peaks in the extreme UV and leads to the observed optical and UV luminosity \cite{LuBonnerot2020, Piro2020, Andalman2022, Price2024, Meza2025radiation, Huang2026_disk_formation}. 

The same processes also shape the early X-ray emission. In recent 3D radiation-hydrodynamic simulations, various shocks can heat gas to up to soft X-ray temperature before a circularized disk forms, the photons escaping along lines of sight with low column density resulting in soft X-ray emission. Before the optical peak, shock dissipation near peri-center can produce an X-ray flash, which is then suppressed as circularization processes build a more optically-thick reprocessing layer \cite{Martire2026, giron2026multigroup}. Such an early flash might have been observed in TDE~2022dsb \cite{giron2026multigroup} and SRGe\,J1310+4443 \cite{Zhang2026_eRO}. With strong apsidal precession, the soft X-rays originate from the shock-heated ($T\gtrsim10^6$\,K) inner accretion flow within the self-intersection radius. The optically-thick gas dispersed by the stream collision and the stream-accretion-flow interaction intermittently obscure it on a few-day dynamical timescale; the emission is strongly angle-dependent and should become more persistent once a circularized disk forms and radiation pressure clears the polar region \cite{Huang2026_disk_formation}.  

Shocks between the fallback stream and the circularizing gas can be the main mechanism to power the rise of the optical light curve, providing a more persistent emission source than the transient shocks discussed above \cite{Steinberg2024}. 
Although the relative contributions of accretion and the various shocks to the multi-band emission during disk formation remain to be tested, there are some common features found in several works \cite{Ryu2023, Martire2026, Huang2026_disk_formation, giron2026multigroup, chan2026unexpectedly}. 
First, shocks are important for producing photons in addition to accretion itself.
Second, an optically-thick reprocessing layer is present over a range of black hole masses, and the emerging bolometric luminosity from the photosphere is largely Eddington-limited.
Third, the photosphere temperature, typically a ${\rm few}\times 10^{4}$\,K, is lower than the inner disk temperature, so the SED peaks in the far-UV to extreme-UV. 
Open questions include the relative importance of the different shocks and how sensitive the late-time evolution is to the details of disk formation.

Despite the many theoretical uncertainties surrounding the early-time disk assembly and circularization processes in TDEs, observational evidence unequivocally confirms that a significant fraction of these events do form accretion disks. This indicates that the physical pathways from disruption to circularization, whether through effective stream-stream collisions, rapid nozzle shocks, or other dissipation mechanisms, must operate effectively in nature, even if their detailed sequence and efficiency remain under debate. The successful formation of these disks establishes the crucial initial condition for the next phase of disk evolution. The subsequent long-term behavior of the accretion flow, with its evolution in mass, accretion rate, and geometry, fundamentally shapes the multi-wavelength emission of a TDE, which we will elaborate on in the following section. 

\subsection{Disk Evolution} \label{subsec:disk_evolution}
\subsubsection{General Considerations and Disk Thermal (In)stability} \label{subsec:thermal_instability}

For a fraction of TDEs, the initial mass accretion rate is expected to be  super-Eddington such that radiation forces play an important role in the initial disk evolution, and the initial disk structure is expected to be geometrically thick.  Energy dissipated in the disk can be spent ejecting mass through disk winds and/or increase the gas entropy through advective heat transport. In the case where turbulent heating is balanced by a mixture of advective and radiative cooling (with a strong advective fraction), the disk is expected to be ``slim'' (have moderate thickness) \cite{Abramowicz1988}. 

As the mass accretion rate drops, the disk will become radiatively efficient, and one naturally expects the TDE disk to go through a thick $\rightarrow$ slim $\rightarrow$ thin evolutionary sequence \cite{Ulmer1999}. The turbulent (sometimes called ``viscous'') redistribution of angular momentum in the disk is thereafter described by the stress tensor component $W^r_\phi$ (or alternatively by a ``turbulent'' kinematic viscosity $\nu$), where the stress tensor has the following formal definition in ideal (GR)MHD $W^{ij}\equiv \left\langle \delta v^i \delta v^j - B^iB^j /4\pi\rho\right\rangle$ 
\cite{Balbus99}. Here we have split the stress into a turbulent Reynolds component (with turbulent velocity fluctuations $\delta v^i$, although these velocity fluctuations could be generated by coherent processes \cite{LuBonnerot2020}) and Maxwell components \cite{Balbus99}. In principle radiation stresses can also enter the evolution \cite{Jiang19}. This stress cannot be computed from first principles, will almost certainly depend on local disk properties, and must be specified in some manner so that the disk equations are closed. The famous Shakura-Sunyaev $\alpha$-prescription ($\nu \sim \alpha H c_s$, \cite{Shakura1973}) assumes that the viscous stress is proportional to the total pressure (which ultimately leads to a turbulent stress $W^r_\phi = - \nu \Omega^2 ({\rm d}\Omega/{\rm d}r)^{-1}$, where $\Omega = \sqrt{GM/r^3}$ in the Newtonian limit). Here $\alpha$ is a dimensionless fudge factor intended to parameterize the amplitude of a saturated turbulent state \cite{Shakura1973}, and the original Shakura-Sunyaev proposal assumes that the pressure is a combination of radiation and gas pressure ($P = P_{\rm gas} + P_{\rm rad}$).  We now know that the magnetic field is the origin of turbulence driven angular momentum transport \cite{Balbus91} and is also of critical importance to the vertical structure of the disk (e.g., \cite{L_Zhang25}).  

It is well known that by assuming the original $\alpha$-viscosity the inner region of a thin disk (where $P \sim P_{\rm rad} \gg P_{\rm gas}$) is thermally unstable, a result going back to Lightman (1974) \cite{Lightman74}. This original formulation neglects any effects owing to the magnetic fields, which are expected to strongly impact stability.  In this framework the slim $\rightarrow$ thin transition is expected to be abrupt (see, e.g., \cite{Piro2025}), and the disk is expected to be susceptible to global limit-cycle behavior (analogous to solutions which are sometimes invoked to explain certain variability states in XRBs, see \cite{Blaes25} for a review). TDE models of such disk instabilities have been developed in one-zone \cite{Shen2014, Lu2022, Piro2025} and 1D \cite{Guo2026} with continuously injected mass from fallback. The limit cycle associated with radiation pressure instability is also one of the models for quasi-periodic X-ray eruptions for which this book has a dedicated disk instability chapter.   

The initial thick/slim $\rightarrow$ thin state transition has been invoked to explain the drastic X-ray decrease seen in jetted TDEs around rest-frame 0.3--1\,yr after discovery. As the disk transitions from a high ($P_\textrm{rad}\propto T^{4}$-dominated) state to a low ($P_\textrm{gas}\propto T$-dominated) state, it becomes much thinner, losing the ability to confine polodial magnetic fields and thereby quenching jet activities \cite{Tchekhovskoy2014, Eftekhari2024}. 
In the limit cycle picture, episodic outflows launched during the high states have also been invoked as a possible explanation for the delayed radio peaks seen in some TDEs (\cite{Wu2026}, \S\ref{subsubsec:radio}). However, one would also expect  UV/optical flares during the high states, which are not observed \cite{vanVelzen2019_late_uv, Mummery2024_fundamental_scaling_relation, Tsuna2026}. Perhaps a stronger constraint comes from the X-rays, where there are not clear large amplitude limit cycle-type flares observed \cite{Guolo2024, Chakraborty2026} on the timescales expected from this radiation pressure instability. The Wien-tail nature of TDE X-ray emission exponentially enhances any temperature variability which a heating-cooling limit cycle should produce, suggesting that such variability should be relatively simple to observe \cite{MummeryTurner24}. 

The lack of clear observational evidence for limit cycle behavior in TDE disks is shared with XRB disks, where the long standing absence of limit cycles is one of the central puzzles regarding the correct closure for the stress (this is reviewed in detail in \cite{Blaes25}). The leading contender for the stabilizing  mechanism is the presence of  strong magnetic fields, an argument which goes back to \cite{Begelman07} and has been applied to TDE disks \cite{Kaur2023, Alush2025_model}. Recent radiation magnetohydrodynamic (RMHD) simulations \cite{L_Zhang25, Zhang2026_RMHD} suggest that two distinct magnetic field topologies and strengths can both stabilize the disk, and this remains an active area of research.

Given this uncertainty, much of the effort devoted to understanding TDE disk evolution has focused on two complementary approaches: (1) 3D general relativistic RMHD (GR-RMHD) simulations of super-Eddington accretion, which are most relevant during the weeks-to-months phase following disruption, and (2) analytical/numerical models of thin disks, which are expected to describe the evolution on timescales of months to years. We review these developments in \S\ref{subsubsec:super-Edd} and \S\ref{subsubsec:thin_disk}, respectively.

\subsubsection{Super-Eddington Thick Disk Evolution} \label{subsubsec:super-Edd}

The initial phases of a TDE are characterized by mass fallback rates that can greatly exceed the Eddington limit, leading to the formation of a geometrically thick, radiation-pressure-dominated accretion flow. Understanding the evolution of this super-Eddington phase is crucial, as it dictates the early multi-wavelength emission and sets the initial conditions for the subsequent thin-disk phase.  While significant uncertainties remain regarding the precise mechanisms of disk formation and circularization, such as the relative roles of stream self-intersection, nozzle shocks, and other dissipation processes, there is broad consensus that an accretion flow can be established on timescales of weeks to months following disruption in many systems, after which the super-Eddington evolution discussed below becomes the dominant physical picture.

Early analytical frameworks for this regime were grounded in the ``slim disk'' solution, where advective cooling balances viscous heating in an optically thick, radiatively inefficient flow \cite{Abramowicz1988}. However, given the highly super-Eddington nature of the fallback, outflows are expected to be driven by large radiation pressure. \cite{Lodato2009} and \cite{Strubbe2009} proposed that a significant fraction of the infalling gas is blown away in a radiatively-driven wind, producing a bright optical/UV flare, and which may produce prompt radio emission when this wind interacts with the circumnuclear region \cite{Goodwin2026}. In a distinct approach, \cite{Coughlin2014} developed the ``Zero-Bernoulli Accretion'' (ZEBRA) model, arguing that the low angular momentum of the debris prevents the initial formation of a standard disk, instead inflating into a quasi-spherical envelope that funnels energy into polar jets.

Detailed super-Eddington disk simulations enabled by modern 3D GR-RMHD and Monte Carlo radiative transfer codes have shed more light on the structure and emission of TDE disks. A key theoretical framework is the unification model proposed by \cite{Dai2018}, which posits that the super-Eddington wind-disk structure is highly anisotropic, and thus the observed emission depends strongly on viewing angle. When viewed nearly face-on, the observer looks down the optically-thin funnel and sees the direct X-rays from the inner disk. When viewed edge-on, the line of sight passes through the dense outflow, which reprocesses the X-rays into lower-energy UV and optical photons. This framework successfully explains the wide range of observed optical-to-X-ray luminosity ratios and the diversity of spectral properties across the TDE population. Observational support for this wind-driven picture comes from the detection of ultra-fast outflows in TDEs, such as ASASSN-14li and TDE\,2022lri \cite{Kara2018, Yao2024, Ajay2025}.

This unification scenario was further validated by \cite{Thomsen2022}. Their work demonstrated that the optical depth of the reprocessing layer depends not only on viewing angle but also on accretion rate. Disks with higher accretion rates produce denser winds, increasing the reprocessing of X-rays into UV/optical photons. As the accretion level declines over time, the funnel effectively opens up, allowing more X-rays to leak out along intermediate viewing angles --- providing a natural explanation for the late-time X-ray brightening observed in some TDEs. Recent numerical simulations by \cite{Qiao2025} further advanced our understanding of viewing-angle dependence in super-Eddington TDE emission. They showed that the observed X-ray and optical luminosities, temperatures, and emission radii can all be explained within the framework of viewing-angle effects.

\subsubsection{Thin Disk Evolution} \label{subsubsec:thin_disk}

The general evolution of the surface density distribution $\Sigma(r,t)$ for an accretion episode well described by a thin disk is given by \cite{Eardley1975, Balbus2017}:
\begin{equation}
     {\partial \Sigma \over \partial t} = \frac{1}{r U^0} {\partial \over \partial r} \left[{U^0\over U_\phi'} {\partial \over \partial r} \left(\frac{r\Sigma W^r_\phi}{U^0}\right) \right]  + {\cal S}(r, t) , \label{eq:disk_rel}
\end{equation}
where $r$ and $t$ are the (Boyer-Lindquist) radius of the disk and the time coordinate, $U^0$ is the time dilation factor,  $U_\phi'$ is the angular momentum gradient of the gas, and $W^r_\phi$ is the $r\phi$ component of the viscous stress tensor. Matter is fed into the disk through some source term ${\cal S}$, which in a TDE might follow the fallback rate. In curved spacetime (Schwarzschild or Kerr), $U^0 \neq 1$; in the Newtonian limit, $U^0 \rightarrow 1$, and the metric becomes flat. Assuming Keplerian rotation, this equation becomes the familiar disk diffusion equation \cite{Lynden-Bell1974, Pringle1981, Bath1981}:
\begin{equation}
    \frac{\partial \Sigma}{\partial t} = \frac{2}{r} \frac{\partial}{ \partial r} \left[ \left({r \over GM}\right)^{1/2}\frac{\partial}{\partial r}\left(r\Sigma W^r_\phi\right)\right] + {\cal S}(r, t) ,
\end{equation}
which can also be written in terms of the turbulent viscosity $\nu$ (see \S\ref{subsec:thermal_instability}).

As matter is redistributed in an accretion flow, the liberated energy heats the gas. Assuming radiative cooling balances turbulent heating, the temperature of the radiation field can be obtained by local energy balance:
\begin{equation}
     \sigma T_R^4 = {3\over 4} \sqrt{GM_\bullet \over r^5} \, \Sigma W^r_\phi\, {\cal R}(r, a_\bullet, M) ,
\end{equation}
where ${\cal R}(r, a_\bullet, M)$ represents relativistic corrections presented in full (see, e.g., \cite{Mummery2020_14li}), which approach 1 at large radii. 
As photons traverse the disk atmosphere they are impacted by both scattering and absorption opacities, such that the ultimate emission sourced from the disk surface is well approximated by a color-corrected blackbody 
\begin{equation}
     I_\nu (\nu ) = f_c^{-4} \, B_\nu(\nu, f_cT_R(r, t)),
\end{equation}
where $B_\nu$ is the Planck function. The color correction factor $f_c$ is generically a function of local disk conditions, and various (calibrated against simulations) forms exist in the literature \cite{Shapiro83,Hubeny00,Done12}.

In principle, to describe the evolving emission from a TDE disk, one needs to solve the disk evolution equations given a source of matter. These solutions can be used to compute the local radiation temperature of the disk, from which  the locally liberated flux can be integrated over the disk surface to produce an observer-frame SED, which could be compared to data. 
This procedure has been performed in numerous works. 
To avoid the thermal instability induced by a stress tensor scaling with the radiation pressure (described in \S\ref{subsec:thermal_instability}), studies adopt a range of stress-tensor prescriptions, including the $\beta$-viscosity ansatz (i.e., $\nu$ is proportional to $P_{\rm gas}$ alone) \cite{Cannizzo1990, vanVelzen2019_late_uv}, highly magnetized disks \cite{Alush2025_model} where $P_{\rm mag}\gg P_{\rm gas}, P_{\rm rad}$, and ad-hoc power-law dependencies on radius  \cite{Mummery2020_14li, Mummery2023_solution}. Fortunately, no matter what (stable) scaling one assumes for the stress tensor (effectively what indices $a, b$ one chooses in $W^r_\phi \propto r^a \Sigma^b$) one always finds a temperature profile which falls off at large radius as $T\sim r^{-3/4}$, a bolometric luminosity which decays as a power law in time $L\sim t^{-(1+c)}$, and a disk size which grows with time $R_{\rm out} \sim t^{2c}$ where $c>0$ depends on the choice of stress parameterization but only very weakly \cite{Pringle1981, Mummery2020_14li}. Observational predictions (aside from stability) are therefore robust to this theoretical uncertainty.   

In the Newtonian limit (which should be a good approximation at large disk radii), Cannizzo et al. \cite{Cannizzo1990} calculated the evolution of a ring structure with ${\cal S}=0$ under $\beta$-viscosity prescription, which first predicted a late-time bolometric luminosity evolution of $L \propto t^{-1.2}$ and the existence of a long-lasting plateau phase of TDE UV/optical emission. Recently, Alush \& Stone \cite{Alush2025_model} show that a magnetized disk with $\alpha$-viscosity (but $P_{\rm mag} \gg P_{\rm rad}$) exhibits a similar late-time decline ($L \propto t^{-5/4}$). Winter-Granic \& Quataert (2026) further considered TDE environments by incorporating mass addition due to fallback, mass loss due to outflows, and irradiation \cite{Winter-Granic2026}. 

While the Newtonian solution can generally fit the UV/optical light curves \cite{vanVelzen2019_late_uv, Alush2026_plateau, Winter-Granic2026}, a careful treatment of relativistic effects is needed to fit the X-ray, which originates close to the innermost stable circular orbit (ISCO). In the relativistic limit, the ${\cal S}=0$ thin disk solution has been computed by Mummery \& Balbus \cite{Balbus2018, Mummery2019I, Mummery2019II, Mummery2020_14li}. 

Here we demonstrate how much information/observational predictions can be gained from simpler arguments (i.e., without solving the full equation). 
The evolutionary timescale of an accretion flow, often dubbed the viscous time, is given by
\begin{equation}
    t_{\rm visc} \approx \alpha^{-1} \, \theta^{-2} \sqrt{r_0^3 \over GM_\bullet}, 
\end{equation}
where $r_0$ is the radius of interest, and $\theta \equiv h/r$ is the disk thickness over radius. The characteristic radial scale of a TDE disk is two times the tidal radius $r_0\simeq 2r_T \simeq 2R_\star (M_\bullet/M_\star)^{1/3}$, meaning that 
\begin{equation}
    t_{\rm visc} \approx \alpha^{-1} \, \theta^{-2} \sqrt{R_\star^3 \over GM_\star} \approx 50\, {\rm d}\, \alpha_{-1}^{-1} \theta_{-1}^{-2} r_\star^{3/2} m_\star^{-1/2} , 
\end{equation}
where we have normalized $\alpha_{-1} = \alpha/0.1, \theta_{-1}=\theta/0.1, r_\star = R_\star/R_\odot, m_\star = M_\star/M_\odot$. This is, broadly speaking, comparable to the fallback time  which is presumably the timescale over which the disk is fed material\footnote{Of course, neither $\alpha$ nor $h/r$ is known from first principles, particularly in the super-Eddington limit, as both depend on the properties of turbulent magnetic field saturation. As a result, this should be taken only as illustrative.}. This means that after $\sim$ a few months, the TDE disk evolution will be reasonably approximated by late-time (simpler) arguments. 

At late times, every solution to the disk evolution equation has a mass accretion rate onto the black hole which decays like
\begin{equation}
    \dot M(t) \propto t^{-n}, \quad\quad t\gtrsim t_{\rm visc},  \label{eq:mdot}
\end{equation}
where $n$ is unknown, but expected to be in the range $n \simeq 1.2-1.3$ \cite{Cannizzo1990, Alush2025_model}. This means that the mass remaining in the TDE disk drops very slowly with time 
\begin{equation}
    M_{\rm disk}(t) \propto t^{1-n}.
\end{equation}
Accretion locally conserves the angular momentum of the flow, which means that the disk must expand to compensate for its dropping mass 
\begin{equation}
    J_{\rm disk}(t) \propto M_{\rm disk}(t) \sqrt{GM_\bullet R_{\rm disk}(t)} \approx {\rm constant}, 
\end{equation}
or 
\begin{equation}
    R_{\rm disk}(t) \propto t^{2n-2}. 
\end{equation}
This global argument only approximately holds, because the disk loses the angular momentum associated with the ISCO\footnote{The ISCO radius $r_{\rm I} = \gamma(a_\bullet) GM_\bullet/c^2$, with $\gamma(a_\bullet)$ the spin dependent function given in \cite{Bardeen72}. For a non-spinning BH, $\gamma(0)=6$; in the maximally spinning limits, $\gamma(+1)=1$ for prograde orbits and $\gamma(-1)=9$ for retrograde orbits, with the sign of $a_\bullet$ defined relative to the orbital angular momentum.} which material carries with it onto the black hole.
This is only a small fraction of the total angular momentum for most of TDE parameter space $f \approx \sqrt{r_{\rm I}/2r_{\rm T}} \approx 0.1 (r_{\rm I}/r_g)^{1/2} (M_\star/M_\odot)^{1/6} (M_\bullet/10^6 M_\odot)^{1/3} (R_\star/R_\odot)^{-1/2}$.
The dropping accretion rate in the inner regions of the disk causes the inner disk temperature to slowly cool with time
\begin{equation}
    T_{\rm peak}(t) \approx 5 \times 10^5 {\rm K} \, \left({L_{\rm bol}(t) \over L_{\rm Edd}}\right)^{1/4} \left({M_\bullet \over 10^6 M_\odot}\right)^{-1/4}  \propto t^{-n/4}, \label{eq:Tpeak}
\end{equation}
which can be derived rigorously (and expressed equivalently in terms of parameters other than $L_{\rm bol}$, e.g. the disk mass and stress parameter etc., see \cite{Mummery2020_14li}), or just from the heuristic $T_R^4 \sim GM\dot M/r^3$ evaluated in the inner disk regions. 

We see that on timescales of months to years, a TDE disk will be characterized by a slowly cooling temperature and a slowly growing area. Each of the following observational predictions follows effectively from the above two statements. 

\begin{figure}
    \centering
    \includegraphics[width=\linewidth]{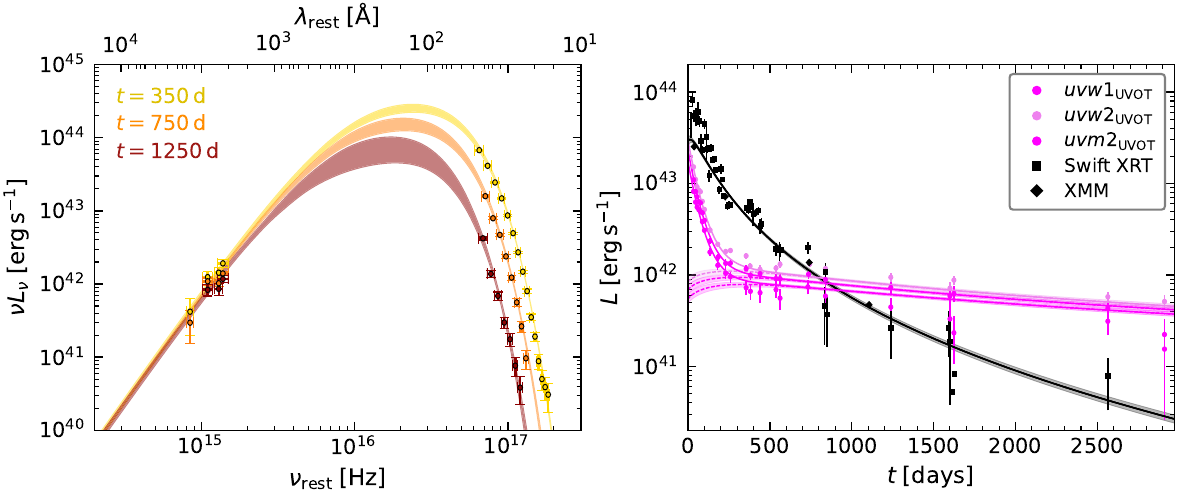}
    \caption{An example of the results of fitting disk models to evolving TDE emission, both (i) in the spectral domain (left panel, from \cite{Guolo2025_14li_hlx1}), and (ii) the time domain (right panel, from \cite{Goodwin2026}). The X-ray emission from ASASSN-14li is well described by inner disk emission at all times, while the optical/UV emission becomes dominated by outer disk emission at $t \gtrsim 1$ year after discovery.  }
    \label{fig:fit_disk}
\end{figure}

The first, and easiest to test, observational prediction is that the temperature inferred from X-ray spectral fitting should decay as a weak power-law in time, with an index $n/4\approx 0.3$. With sufficient late-time X-ray data the temperature evolution of the disks can be directly observed, and on the population level temperature decays are well described by shallow power-laws \cite{Guolo2024}. Individual detailed fits to single sources show precisely the same cooling behavior \cite{Guolo2025_14li_hlx1} (see Figure \ref{fig:fit_disk}). 

The spectral shape of the X-ray emission is determined by the relative amplitude of the temperature and the observing band. From the above expression evaluated at $L_{\rm bol, peak} \approx L_{\rm edd}$, the maximum observed temperature of a TDE disk is typically 
\begin{equation}
    k_{\rm B} f_{\rm col} T_{\rm max} \approx 100\, \left({f_{\rm col}\over 2}\right) \left({M_\bullet \over 10^6 M_\odot}\right)^{-1/4} {\rm eV}.
\end{equation}
While this scale can be derived from  fundamental theory, it could equally well  simply be taken to be an observational fact with a large body of literature finding $k_{\rm B} T\sim 100$\,eV blackbodies adequately describing TDE X-ray spectra \cite{Saxton2020, Guolo2024, Chakraborty2026}. This means that an X-ray observation (typically taken at photon energies $E_{\rm obs} > 300$ eV) probes the Wien tail of the disk, where only the hottest disk regions are ``seen'' in the X-rays. It can be proven that the spectrum in this regime is given by \cite{Mummery2020_14li}
\begin{equation}
    \nu L_\nu \propto \nu^4  R^2_{\rm peak} \, \left({k_B T_{\rm peak} \over h\nu}\right) \, \exp\left(-{h\nu \over k_B T_{\rm peak}}\right) ,
\end{equation}
or equivalently, that the integrated luminosity across the X-ray band (i.e., above frequencies $\nu_l$) is given by
\begin{equation}
    L_X \propto \nu_l^4 R^2_{\rm peak} \, \left({k_B T_{\rm peak} \over h\nu_l}\right)^2 \, \exp\left(-{h\nu_l \over k_B T_{\rm peak}}\right) .
\end{equation}
The above functional form provides a good description of the X-ray spectral data \cite{Mummery2023_xray, Guolo2024} seen in TDEs, and from the fits the radius of the peak temperature ($R_{\rm peak}=49/36 R_{\rm in}$) can be extracted. Associating $R_{\rm in}$ with the ISCO produces black hole mass estimates consistent with estimates from galactic scaling relationships \cite{Mummery2023_xray, Guolo2024}. 

The above luminosity scaling shows that TDE X-ray light curves will not decay as a power-law in time, but instead with a characteristic late-time profile of 
\begin{equation}
    L_X(t) \propto t^{-n/2} \, \exp(-A(t/t_{\rm visc})^{n/4}). 
\end{equation}
With $n \approx 1.2-1.3$ this is generally faster than a power-law, but slower than a pure exponential decay, something seen in observations \cite{Mummery2020_14li, Guolo2025_tvisc} (see Figure \ref{fig:fit_disk}). 

The expression above naturally explains the diversity seen in the long-term X-ray decay rates of TDEs, as it is sensitive to the microphysics of the accretion process (e.g. $\alpha$, $h/r$), which can vary widely across a population (unlike the naive fallback time, which is set by more macroscopic properties). 
The range of values spanned for plausible changes in these parameters comfortably spans the range seen in TDEs \cite{Guolo2025_tvisc}, which go from the very short $t_{\rm visc} \simeq 15\, {\rm d}$ (TDE\,2019dsg), to moderate $t_{\rm visc} \simeq 470\, {\rm d}$ (ASASSN-14li) out to very large $t_{\rm visc} \simeq 2300\, {\rm d}$ (GSN 069). When suitably normalized by $t_{\rm visc}$, however, all these apparently disparate light curves can be suitably standardized \cite{Guolo2025_tvisc}. 

It is not just in the X-rays that accretion disk emission is observed in TDE systems. At late times ($\Delta t \gtrsim 1-2$ years from the onset of the transient flare), the optical/UV emission from TDEs transitions into a nearly time-independent ``plateau phase'' \cite{vanVelzen2019_late_uv, Mummery2020_14li, Mummery2024_fundamental_scaling_relation}, which can be understood as the optical/UV flux of the event becoming dominated by direct emission from a disk (Figure \ref{fig:fit_disk}). 

\begin{figure}
    \centering
    \includegraphics[width=\linewidth]{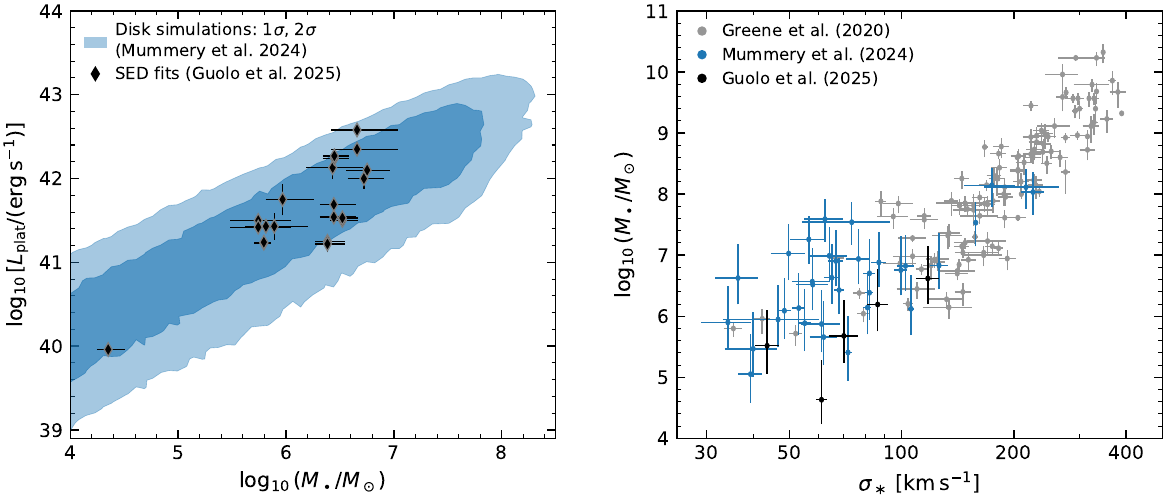}
    \caption{The simple utility of late time UV and X-ray emission in TDEs. \textit{Left}: figure from Guolo et al. \cite{Guolo2025_sed_sample}. The blue regions show $1\sigma$ and $2\sigma$ contours from theoretical correlation between UV plateau luminosity and black hole mass \cite{Mummery2024_fundamental_scaling_relation}. Black points show measurements of the $L_{\rm plat}$ from UV photometric observations and $M_\bullet$ from late-time X-ray and UV SED fitting. \textit{Right:} black hole masses from dynamical measurements \cite{Greene2020}, TDE late-time plateau luminosity $L_{\rm plat}$ \cite{Mummery2024_fundamental_scaling_relation}, and X-ray/UV/optical broadband fitting \cite{Guolo2025_sed_sample}, versus velocity dispersion of the host galaxy nucleus. The TDE results are consistent with the $M_\bullet-\sigma_\ast$ relation and extend to lower masses. }
    \label{fig:late_time}
\end{figure}

The gross properties of the optical/UV plateau can be understood from simple arguments. Let us, for simplicity, assume that the plateau luminosity results from the Rayleigh-Jeans tail of the disk. The same calculation can be done for the mid-frequency region of the flow (which is the relevant spectral region for many observed TDEs \cite{Guolo2025_sed_sample}) but this is somewhat more complicated. In this simple limit 
\begin{equation}
    \nu L_\nu \propto R^2_{\rm out}(t) T_{\rm min}(t) ,
\end{equation}
where $T_{\rm min}(t) \propto T_{\rm peak}(t) R^{-3/4}_{\rm out}(t)$, or 
\begin{equation}
    \nu L_\nu \propto R^{5/4}_{\rm out}(t) T_{\rm peak}(t) \propto t^{(9n-10)/4} ,
\end{equation}
for $n\approx 1.2$ this index is $\approx 0.2$, e.g., a very slow evolution (explaining the dramatic transition in the light curve morphology). A more careful calculation shows that the amplitude of this Rayleigh-Jeans flux scales with black hole mass as 
\begin{equation}
    \nu L_\nu  \propto M_\bullet^{2/3}. 
\end{equation}
Exactly the same black hole mass scaling is found in the mid-frequency region of the disk spectrum \cite{Mummery2024_fundamental_scaling_relation}, meaning that the entire plateau population should fall on a single scaling.
This scaling is seen in the data \cite{Mummery2024_fundamental_scaling_relation, Guolo2025_sed_sample}, and can be used to infer the mass of the black hole in the center of the event (producing results consistent with galactic scaling relationships \cite{Mummery2024_fundamental_scaling_relation,Mummery_vanVelzen2025, Ramsden25}). 
The calibration of the scaling relationships used in Figure \ref{fig:late_time} assumes that all of the bound debris has already fallen back, an assumption that should get increasingly accurate with time but is more uncertain at early times (of order a few fallback times), and that the disk is circular $e\approx 0$. This second approximation enters the projected area of the disk, but only at the level of $\sim (1+e)^{5/4}$ in the Rayleigh-Jeans tail, or a maximum error of the order $\sim 2$.

Combining the above two results, one would expect that at times $\Delta t \gtrsim 1-2$ years post discovery, the entire optical/UV--X-ray SED of TDEs should be explained entirely with emission resulting from compact accretion flows. A recent compilation \cite{Guolo2025_sed_sample} of 16 TDEs showed that this is indeed the case, finding no need for additional emission components at these late times (Figure \ref{fig:fit_disk}). 

The very slow dropping of the mass in a TDE disk with time $M_{\rm disk}(t) \propto t^{1-n}$, coupled with these late-time disk dominated spectra, contributes naturally to the resolution of the so-called ``missing energy problem'' in TDEs \cite{Piran2015, Wen2020}.\footnote{Other proposed explanations, which are not mutually exclusive, include energy radiated in the unobservable EUV, as also suggested by dust-reprocessed IR emission \cite{Lu2018, Wu2025}; low radiative efficiency from shock power \cite{Jiang2016, Steinberg2024} or super-Eddington flows \cite{Dai2018, Martire2026, Huang2026_disk_formation}; and the fact that much of the bound debris returns long after the optical peak \cite{Guillochon2013, Mockler2021}.}
Simply put, it takes a very long time to drain away all of the material in a TDE flow (because it is constrained by angular momentum conservation), and even one decade after the event many TDEs are still observed to be accreting at $\sim 10\%$ of the Eddington rate \cite{Guolo2025_sed_sample}.

We finish by discussing the population level predictions of simple TDE disk theory.  At fixed Eddington ratio, one expects that the disk peak temperature satisfies $T_{\rm peak} \propto M_\bullet^{-1/4}$ --- a theoretical correlation that is consistent with observations \cite{Guolo2025_sed_sample}. At peak X-ray brightness, a substantial fraction of TDE disks reach the Eddington (bolometric) luminosity \cite{Mummery2023_xray, Guolo2025_sed_sample}. Substituting this into the Wien-tail formula, one finds
\begin{equation}
    L_{X, {\rm max}} \propto M_\bullet^{3/2} \, \exp(-AM_\bullet^{1/4}), 
\end{equation}
i.e., a growing power-law multiplied by a decaying exponential. It turns out that these scalings approximately cancel out, leaving a roughly black hole mass-independent luminosity scale of \cite{Mum21}
\begin{equation}
    L_{X, {\rm max}} \approx 10^{44} \, {\rm erg\,s^{-1}}.  
\end{equation}
This characteristic scale is consistent with the peak X-ray luminosity observed in (non-jetted) TDEs: TDEs with peak $L_{\rm X} = 10^{45}\,{\rm erg\,s^{-1}}$ are intrinsically $\sim100$ times rarer than those at $L_{\rm X}=10^{44}\,{\rm erg\,s^{-1}}$. This result (of a break in the TDE X-ray luminosity function) has been seen in heterogeneous X-ray follow up programs of optical TDEs and homogeneous X-ray surveys (see \S\ref{subsubsec:xray} and the right panel of Figure~\ref{fig:lum_func}). 

There remains much to learn regarding even the simple X-ray (inner disk) properties of TDEs, including variability on all timescales. Recent observational analyses of short timescale variability of XMM observations of TDEs \cite{Chakraborty2026} show energy dependent variability consistent with the temperature variability expected from magnetically-driven disk turbulence \cite{Mummery25_vary}, like those seen in simulations of stochastic disks \cite{Turner23, MummeryTurner24}. The medium to long timescale variability (days-weeks-months) includes fascinating features such as pronounced dips and flares, which is an exciting avenue for further observational, numerical and theoretical study. 

\subsection{Disk State Transitions} \label{subsec:state_transition}

Decades of studies of XRBs have established that, during the decay of an outburst, the accretion flow transitions from the canonical high/soft state to the low/hard state at an Eddington ratio of $L_{\rm bol}/L_{\rm Edd}\sim0.03$ \cite{Maccarone2003, Dunn2010, Tetarenko2016, VahdatMotlagh2019}. 
Since the TDE accretion rate declines over time (c.f., Eq.~\ref{eq:mdot}), a TDE disk is expected to cross this threshold during its late-time evolution.

Several changes accompany this transition. The most prominent is the X-ray spectral change from soft to hard: the thermal disk component fades, and a power-law component dominates. This is commonly interpreted as a change in the geometry of the inner flow. Below a few per cent of Eddington, the inner thin disk is thought to truncate into a hot, radiatively inefficient flow or corona, in which disk photons are inverse-Compton scattered to higher energies \cite{Yuan2014}.
TDEs appear to follow the same sequence. The first hint came from a power-law X-ray spectrum detected in an optically selected TDE several years after discovery \cite{Jonker2020}. 
A clear single-event case is TDE\,2018fyk, in which dense monitoring revealed a soft-to-hard transition at $L_{\rm bol}\sim$ a few $\times10^{-2}\,L_{\rm Edd}$. The transition was accompanied by a strengthening corona and the emergence of high-frequency X-ray variability, closely mirroring XRB outbursts \cite{Wevers2021}. Late-time spectral hardening has since been reported in several other events \cite{Yao2022, Cao2024, Berger2026}. 

Coupling time-dependent relativistic disk models (\S\ref{subsubsec:thin_disk}) to a corona that switches on below a critical Eddington ratio, $f_{\rm Edd}\sim0.01$, reproduces the late-time hard X-ray emission of TDEs \cite{MummeryBalbus2021, Mummery2026_state_transition}. Because the late-time accretion rate is set by the disk mass and viscous time, both independent of $M_\bullet$, while $\dot M_{\rm Edd}\propto M_\bullet$, the time to reach the transition scales as $t_{\rm tr}\propto M_\bullet^{-1/n}$ \cite{Mummery2026_state_transition}, so TDEs around more massive black holes reach the hard state sooner. This trend is broadly consistent with TDE observations at a population level \cite{Yao2026}. 
As noted in \S\ref{subsubsec:xray}, TDE coronae are softer than those of AGN in the hard state, implying a lower Compton parameter $y\propto kT_e\max(\tau_e,\tau_e^2)$. Spectral fits of individual events favor cooler electron temperatures ($kT_e\sim$ few keV) and higher optical depths, plausibly because the hot, luminous disk photons Compton-cool the corona efficiently \cite{Liu2023_pTDE, Cao2023, Cao2024, Guolo2024, Saxton2025, Chakraborty2026}.

The soft-to-hard transition is also expected to be accompanied by the launch of a jet \cite{Fender2004}. This too is consistent with TDE observations at a population level: the delayed radio flares seen in many TDEs (Figure~\ref{fig:radio_lc}) appear when the accretion rate falls to a critical value comparable to the XRB transition \cite{Goodwin2026}. 
XRB compact jets show flat or inverted spectra from the superposition of many self-absorbed synchrotron zones, whereas the delayed TDE flares are optically thin down to $\approx2$\,GHz \cite{Goodwin2026}. Since a MBH jet evolves on much longer timescales than an XRB jet, it has likely not yet developed a flat spectrum within the observed bands \cite{Goodwin2026}. The steep rise of the delayed flares nonetheless requires sustained energy injection, consistent with a newly launched compact jet rather than a single ejection.

\section{Black Hole Demographics}
\label{sec:host_bh}

TDEs provide a unique probe of MBH demographics, including the MBH mass function, spin distribution, occupation fraction, and spatial distribution. In this section, we summarize methods proposed to constrain $M_\bullet$ using TDE observables (\S\ref{subsec:Mbh_mass}), as well as the current, still limited, applications of TDEs for constraining MBH spin (\S\ref{subsec:spin}).
We discuss evidence from TDE observations that $10^5<M_\bullet<10^6\,M_\odot$ MBHs are abundant in the nuclei of $10^9$--$10^{10}\,M_\odot$ galaxies (\S\ref{subsec:GammaLC_ftde}), and that $10^4<M_\bullet<10^6\,M_\odot$ MBHs exist at off-center locations (\S\ref{subsec:off_nuclear}). 

\subsection{Black Hole Mass Measurement} \label{subsec:Mbh_mass}
A number of approaches have been proposed to constrain MBH masses using TDE observations, including those discussed in \S\ref{sec:disk}. Here, we summarize commonly used methods and their applications to TDEs.

\subsubsection{Based on Host Galaxy Scaling Relations} \label{subsubsec:Mbh_nuclei_scaling_relation}

Empirical correlations between MBH mass and host galaxy properties provide the most widely used mass estimates for TDEs. These include relations with the stellar velocity dispersion ($M_{\bullet}$--$\sigma_\star$), bulge stellar mass, and total galaxy stellar mass (e.g., \cite{Kormendy2013, Reines2015, Greene2020}). Because these estimates do not depend on modeling the transient emission, they provide an external reference for evaluating TDE-based mass estimators.

The main limitation arises in the intermediate-mass black hole (IMBH) regime, where existing scaling relations have substantial scatter and their extrapolation to lower black hole masses remains uncertain \cite{Greene2020}. These relations are also difficult to apply to off-nuclear TDEs (see \S\ref{subsec:off_nuclear}), whose black holes may reside in massive star clusters or stripped galactic nuclei rather than at the centers of intact galaxies. 

\subsubsection{Based on TDE UV/optical Early-time Properties} \label{subsubsec:Mbh_opt_peak}

Common approaches that determine $M_\bullet$ using observations of TDE flares around UV/optical peak include the TDE module in \texttt{MOSFiT} \cite{Guillochon2018, Mockler2019}, \texttt{TDEmass} \cite{Ryu2020, Krolik2025}, the cooling envelope model \cite{Metzger2022_TDE}, and empirical scaling relations \cite{Mummery2024_fundamental_scaling_relation}.

\texttt{MOSFiT} assumes that the mass fallback rate can be scaled from the fiducial hydrodynamic simulation of polytropic zero-age main-sequence stars around a $10^6\,M_\odot$ MBH with various impact parameters \cite{Guillochon2013}, using the scaling relations for the characteristic fall-back time $t_{\rm fb} \propto M_\bullet^{1/2} m_\ast^{-1} r_\ast^{3/2}$ (c.f., Eq.~\ref{eq:tfb}), and the peak mass fall-back rate $\dot M_{\rm fb, peak} = M_\ast / (3t_{\rm fb}) \propto M_\bullet^{-1/2} m_\ast^2 r_\ast^{-3/2}$. It further assumes that the fall-back is converted to radiation with a constant efficiency $\epsilon$ and a viscous delay timescale. Thermalization is effective such that the emergent SED from the photosphere is a blackbody with a size that has a power-law dependence on the luminosity. Applications of this model to TDE samples have found that objects with larger inferred $M_\bullet$ tend to require higher radiative efficiencies \cite{Mockler2021, Nicholl2022}.

\texttt{TDEmass} assumes slow debris circularization, where shocks produced by stream self-intersections near the orbital apocenter power the optical/UV emission. It uses the peak bolometric luminosity and temperature to infer $M_\bullet$ and $M_\ast$ based on analytic prescriptions calibrated with hydrodynamic simulations of the disruption process \cite{Ryu2020}. For fixed other parameters, the peak luminosity roughly follows $L_{\rm rad, peak} \propto M_\bullet^{-3/8}$, and $T_{\rm peak}$ weakly depends on $M_\bullet$ when cooling is slow. This model is expected to be less applicable to systems with $M_\bullet\gtrsim10^7\,M_\odot$, where circularization is likely more efficient (see \S\ref{subsec:disk_formation}).

The cooling envelope model assumes rapid circularization, but the circularized material does not immediately accrete onto the MBH. Instead, it forms a hot, radiation-supported envelope that loses energy and contracts over time \cite{Metzger2022_TDE}. A version of this model has been implemented in \texttt{REDBACK} \cite{Sarin2024} and applied to the multi-band light curves of TDEs at $t\gtrsim t_{\rm fb}$ \cite{Sarin2024_TDE}. To first order, the bolometric luminosity is regulated near the Eddington luminosity, $L_{\rm bol}\simeq L_{\rm Edd}\propto M_\bullet$, providing a constraint on $M_\bullet$.

In practice, the above-mentioned models have been applied to multiple individual TDEs and can explain some aspects of the observations. Several studies have found that the $M_\bullet$ values inferred from these models are not always consistent with those obtained from host-galaxy scaling relations \cite{Ramsden2022, Hammerstein2023, Alexander2026, Wise2026}. These discrepancies are likely related to our still incomplete understanding of debris circularization and disk formation processes (\S\ref{subsec:disk_formation}). Future work is needed to identify missing physics in current models and to determine the regimes in which each model is most applicable.

Apart from these models, \cite{Mummery2024_fundamental_scaling_relation} derived an empirical relationship between peak $g$-band luminosity and black hole mass (dashed line in Figure~\ref{fig:Mgpeak_thalf}, bottom panel):
\begin{align}
   {\rm log}_{10}(M_\bullet / M_\odot)  =  (6.52\pm0.06) +(0.98\pm0.10) \times {\rm log}_{10}(L_{g, \rm peak}/10^{43}{\rm erg\,s^{-1}}), \label{eq:Mbh_Lgpeak_M24}
\end{align}
with an intrinsic scatter of $\epsilon = 0.53\pm0.04$\,dex.

Several events with $L_{g,\rm peak}\lesssim10^{43}\,{\rm erg\,s^{-1}}$ and $M_\bullet\gtrsim10^7\,M_\odot$ lie well above this relation. These include TDE-CrL events, whose optical emission may contain a substantial echo contribution, and subluminous featureless events, whose unusually long durations suggest that additional processes may redistribute the radiated energy over longer timescales, reducing the peak luminosity. Their optical peaks may therefore trace different physical processes from those governing the main population. 
Excluding all TDE-CrL events and featureless events with $M_{g,\rm peak}>-19$, we refit the remaining 46 ZTF TDEs using the same likelihood prescription. We obtain (dotted line in Figure~\ref{fig:Mgpeak_thalf}, bottom panel):
\begin{align}
   {\rm log}_{10}(M_\bullet / M_\odot)  =  (6.20\pm0.15) +(1.18\pm 0.22) \times {\rm log}_{10}(L_{g, \rm peak}/10^{43}{\rm erg\,s^{-1}}), \label{eq:Mbh_Lgpeak_thiswork}
\end{align}
with an intrinsic scatter of $\epsilon = 0.65\pm0.10$\,dex. 

Although this positive correlation is seen over more than three orders of magnitude in $M_{\bullet}$, no significant correlation is evident within individual spectroscopic classes. 
If lower-mass black holes typically produce intrinsically fainter flares, the observed sample used to calibrate this relation will preferentially include the luminous tail of their TDE population. This selection effect might bias the calibrated relation toward systematically overestimating the black hole masses of subluminous events. Further observational studies are needed to quantify the impact of selection effects, while theoretical work is needed to clarify the physical origin of this correlation.

\subsubsection{Based on Late-time UV/optical Plateau and X-ray Spectral Modeling}

Given that the late-time X-ray, UV, and optical emission from many TDEs can be described by direct disk emission (see \S\ref{subsubsec:thin_disk}), one could use predictions of disk models to measure $M_\bullet$. There exist two complementary methods: using UV/optical plateau luminosity and using SED modeling that includes the X-ray band.

The UV/optical bands fall on either the RJ ($L_\nu \propto \nu^2$) or middle ($L_\nu \propto \nu^{1/3}$) frequencies of the disk SED, and $L_{\rm plat} \propto M_{\rm BH}^{2/3}$ \cite{Mummery2024_fundamental_scaling_relation}. The thin disk model of \cite{Mummery2024_fundamental_scaling_relation} predicts:
\begin{align}
    {\rm log}_{10}(M_\bullet / M_\odot) = 1.50\times{\rm log}_{10}(L_{\rm plat}/10^{43}\,{\rm erg\,s^{-1}}) + b, \label{eq:Mbh_Lplat}
\end{align}
where $b=9.0$ in the rest-frame $g$ band ($\nu = 6\times 10^{14}$\,Hz), and $b=8.3$ in the rest-frame NUV band ($\nu = 10^{15}$\,Hz).
While this method carries large intrinsic scatter ($\sim 0.75$\,dex), the inferred $M_{\rm BH}$ values are consistent with host galaxy scaling relations across the TDE population \cite{Mummery2024_fundamental_scaling_relation} (see Figure~\ref{fig:late_time}).  

When $M_{\rm BH}\lesssim 10^{6.5}\,M_\odot$, the disk is sufficiently hot that X-ray observations probe the Wien tail, where the spectral shape constrains $T_{\rm peak}$ (see Eq.~\ref{eq:Tpeak}), and the normalization probes the inner disk radius, $R_{\rm in}$. Applying thin disk SED modeling (\texttt{kerrSED}; \cite{Guolo2025_14li_hlx1}) to known TDEs and associating $R_{\rm in}$ with the ISCO $r_{\rm I}$ yields $M_{\rm BH}$ estimates consistent with galactic scaling relationships \cite{Guolo2025_sed_sample} (see Figure~\ref{fig:late_time}). This method is more precise than $M_\bullet$ derived solely from Eq.~\ref{eq:Mbh_Lplat}, and high signal-to-noise spectra in the soft X-ray band are required.

\subsubsection{Other Methods}

Several additional methods can constrain $M_\bullet$, although their application is limited to TDEs with specific observational signatures.

For example, X-ray quasi-periodic oscillations (QPOs) provide characteristic timescales that can be associated with orbital motion near the black hole. For a specified dimensionless radius and spin, these frequencies scale as $\nu_{\rm QPO}\propto M_\bullet^{-1}$. This technique requires bright X-ray emission for QPO detection \cite{Zhang2025_J2150}.

For TDEs with on-axis relativistic jets, rapid X-ray variability and the time of jet shut-off provide additional constraints. The shortest variability timescale constrains the size of the emitting region through causality and can place an upper bound on $M_\bullet$ if this size is tied to the gravitational radius \cite{Burrows2011, Bloom2011, Pasham2023, Yao2024_22cmc}. If an abrupt X-ray decline marks jet shut-off as the accretion rate drops below the Eddington rate, its timing and luminosity might constrain $M_\bullet$ under specific model assumptions \cite{Tchekhovskoy2014, Eftekhari2024}. However, deep late-time optical/IR imaging of the host galaxies of jetted TDEs is still needed to calibrate these estimates against host-galaxy scaling relations.  

\subsection{Black Hole Spin Measurement} \label{subsec:spin}

The effects of black hole spin on TDE observables have been explored in some theoretical studies. During the initial disruption phase, for an equatorial stellar orbit aligned with the black hole spin axis, retrograde (prograde) black hole spin enhances (reduces) the apsidal precession angle relative to a non-spinning black hole, leading to more (less) efficient stream self-intersection and shorter (longer) circularization timescales \cite{Hayasaki2016}. If a relativistic jet is launched, presumably through the Blandford--Znajek mechanism \cite{Blandford1977}, the jet power depends on the black hole spin parameter $a_\bullet$ \cite{Tchekhovskoy2014}. For misaligned stellar orbits, nodal precession induced by the Lense--Thirring effect can introduce additional vertical offset to the fallback and returning stream, which can delay the initial energy dissipation \cite{guillochon2015dark, Jiang2016, Hayasaki2016, gafton2019tidal}. The accretion disk or jet may also undergo Lense--Thirring precession, with the characteristic precession timescale depending on $a_\bullet$ \cite{Stone2012_LT, Franchini2016, Teboul2023}. Since the inner disk extends closer to the BH with higher $a_\bullet$, the spin affects the shape of the disk (X-ray) spectrum \cite{Wen2022, Mummery2023_xray}. Finally, because the Hills mass depends on spin, the upper end of the observed TDE black hole mass function provides a population-level constraint on the spin distribution of quiescent black holes \cite{Kesden2012, Du2022, Huang2024_spin}.

Compared with black hole mass measurements, observational constraints on TDE black hole spins remain in their infancy. 
For example, the X-ray variability of TDE\,2020ocn has been interpreted as possible Lense--Thirring precession of a misaligned accretion flow, implying $0.05\lesssim |a_\bullet|\lesssim 0.5$ \cite{Pasham2024_20ocn} (see also \cite{Cao2024}). Constrains on $a_\bullet$ have been obtained using TDE X-ray continuum fitting, although the inferred values depend on whether thin-disk or slim-disk models are adopted \cite{Wen2021, Guolo2025_sed_sample}. 
For TDEs occurring around high-mass MBHs ($M_\bullet\gtrsim10^8\,M_\odot$), the requirement that the star is disrupted outside the event horizon can place lower limits on the spin, although these constraints depend on assumptions about the stellar mass function \cite{Leloudas2016, Mummery2024_spin}. In some (on-axis) jetted TDEs, lower limits on $a_\bullet$ have been inferred for Swift\,J1644+57 ($a_\bullet \gtrsim 0.7$) and AT\,2022cmc ($a_\bullet \gtrsim 0.3$) \cite{Andreoni2022}.

We note that, while TDEs provide several promising avenues for measuring black hole spin, current constraints generally rely on strong model assumptions and remain tentative. Further validation with larger samples and consistency checks among different methods are needed.

\subsection{From Loss Cone Rate to Black Hole Mass Function and Occupation Fraction} \label{subsec:GammaLC_ftde}

The fact that every high mass galaxy has a central MBH is by now a well known observational fact \cite{Kormendy2013}; in other words, the galactic nuclei ``occupation fraction'' $f_{\rm occ}\approx1$ for $M_{\rm gal}>10^{10}\,M_\odot$. As such, the present-day galactic nuclei black hole mass function (BHMF) has (in the range of $M_{\bullet}\gtrsim 10^6\,M_\odot$) been constrained using empirical host galaxy scaling relations and the measured distribution of galaxy properties \cite{Kelly2012}. 
In the center of a few nearby dwarf galaxies, however, stellar dynamical measurements have placed stringent upper limits on the BH mass, suggesting that $f_{\rm occ}<1$ at lower masses (e.g., \cite{Gebhardt2001}). 
At the same time, the existence of AGN in dwarf galaxies weighing $10^7\,M_\odot<M_{\rm gal}<10^9\,M_\odot$ indicates that $f_{\rm occ}>0$ in this mass range (e.g., \cite{Reines2013, Zou2025}).
The shape of the galaxy nuclei BHMF and $f_{\rm occ}$ at the low mass end encode information about the black hole seeding mechanisms and their mass assembly history \cite{Greene2020, Inayoshi2020}. 

Using statistical samples of nearby nuclear TDEs, one can (in principle) infer the galactic nuclei BHMF and, with the addition of a galaxy mass function (GMF), the occupation fraction $f_{\rm occ}$:
\begin{align}
\Gamma_{\rm TDE}(M_\bullet) &= \text{BHMF} \times \Gamma_{\rm LC}(M_\bullet) \times f_{\rm TDE} (M_\bullet)  \label{eq:tde_bhmf}\\
\Gamma_{\rm TDE}(M_{\rm gal}) &= \text{GMF} \times f_{\rm occ}(M_{\rm gal}) \times \Gamma_{\rm LC} (M_{\rm gal}) \times f_{\rm TDE} (M_{\rm gal}) \label{eq:tde_focc}
\end{align}
Here, $\Gamma_{\rm TDE}$ is the volumetric TDE rate as a function of $M_\bullet$ or $M_{\rm gal}$, which can be measured from a systematic TDE search. 
The loss-cone rate $\Gamma_{\rm LC}$ depends on both $M_\bullet$ and the distributions of stars and compact objects at $\lesssim R_{\rm infl}$ \cite{Merritt2013, Stone2016}. 
The $f_{\rm TDE}$ term describes the fraction of stars scattered into the loss cone that produce observable TDEs. This factor is close to unity for low-mass MBHs, but declines rapidly at higher masses, where stars are swallowed whole before disruption can occur. The decline sets in at higher masses if the black hole spins faster or if the stellar population is younger \cite{Huang2024_spin}. 
$f_{\rm TDE}$ might also become very small in galaxies whose nuclei are deep in the empty loss cone regime, such that full disruptions do not regularly occur and stars suffer a ``death by a thousand cuts'' with many (potentially unobservable) partial disruptions \cite{Broggi2024}. 

\begin{figure}
    \centering
    \includegraphics[width=\textwidth]{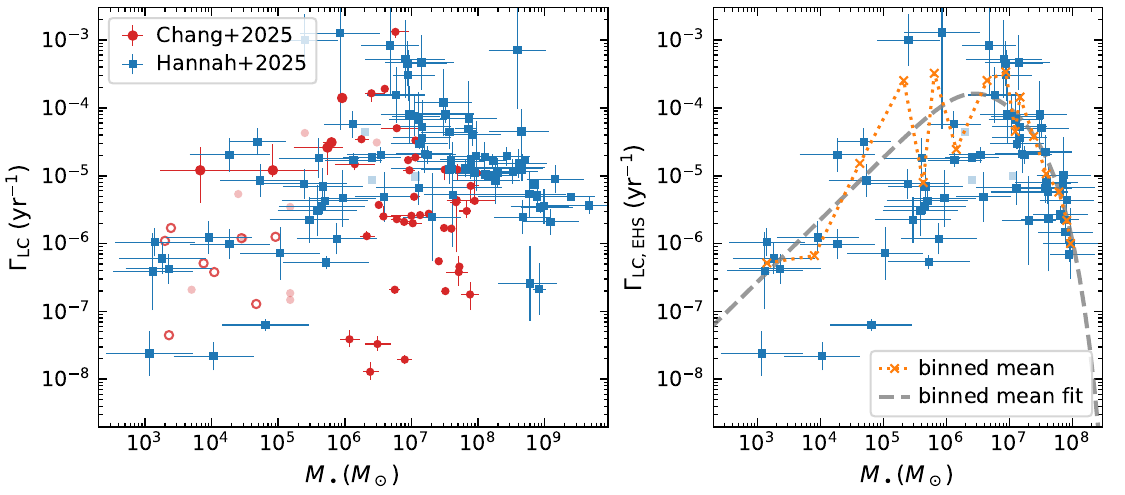}
    \caption{Recent theoretical calculations of the loss cone TDE rate without (left) and with (right) event horizon suppression (EHS) \cite{Chang2025_rate, Hannah2025}. The dashed line in the right panel shows the best-fit broken power-law with exponential cutoff at high masses (Eq.~\ref{eq:Gamma_LCEHS}). }\label{fig:GammafTDE}
\end{figure}

The left panel of Figure~\ref{fig:GammafTDE} shows two independent loss cone calculations using different samples of nearby galaxies \cite{Chang2025_rate, Hannah2025}. We note that a major uncertainty in such calculations is that at $M_\bullet<10^6\,M_\odot$, the black hole masses are not dynamically constrained but are instead inferred using empirical host galaxy scaling relations (the $M_{\bullet}$--$\sigma_\ast$ or $M_{\bullet}$--$M_{\rm gal}$ relations; \cite{Greene2020}). For supermassive black holes ($M_\bullet>10^6\,M_\odot$), the rates found by Chang et al. (2025) are $\sim1$\,dex lower than those found by Hannah et al. (2025; hereafter H25), which likely originates from the fact that the mass profile adopted by the former comes from low-resolution data. However, a commonality is that $\Gamma_{\rm LC}$ peaks around $M_\bullet \sim 10^6$--$ 10^7\,M_\odot$ (or $M_{\rm gal} \sim 10^9$--$10^{10}\,M_\odot$), and decreases at higher and lower masses. A similar result was also found by Polkas et al. (2024), which employed the semianalytic galaxy formation model \textit{L-Galaxies}\texttt{BH} to predict TDE rate over cosmological timescales \cite{Polkas2024}.

H25 also computed $\Gamma_{\rm LC, EHS} \equiv \Gamma_{\rm LC} \times f_{\rm TDE}$ for their galaxy sample (Figure~\ref{fig:GammafTDE}, right panel). Fitting the binned mean rate using a smoothly broken power-law with a high-mass exponential cutoff:
\begin{align}
    \Gamma_{\rm LC, EHS} = \Gamma_0 \left[ \left(\frac{M_\bullet}{M_{\rm b}}\right)^{-s \beta_1} +  \left(\frac{M_\bullet}{M_{\rm b}}\right)^{-s \beta_2}\right]^{-1/s} \times {\rm exp}\left[-\left(\frac{M_\bullet}{M_{\rm c}}\right)^{\gamma}\right], \label{eq:Gamma_LCEHS}
\end{align}
we obtain (with $s=1$ and $\gamma=1$ fixed) ${\rm log}(\Gamma_0/{\rm yr^{-1}})=-3.44_{-0.34}^{+0.30}$, ${\rm log}(M_{\rm b}/M_\odot) = 6.40_{-0.50}^{+0.38}$, $\beta_1 = 0.92\pm 0.18$, $\beta_2 = -0.56_{-0.89}^{+0.75}$, and ${\rm log}(M_{\rm c}/M_\odot) = 7.43_{-0.27}^{+0.45}$.

\begin{figure}
    \centering
    \includegraphics[width=\textwidth]{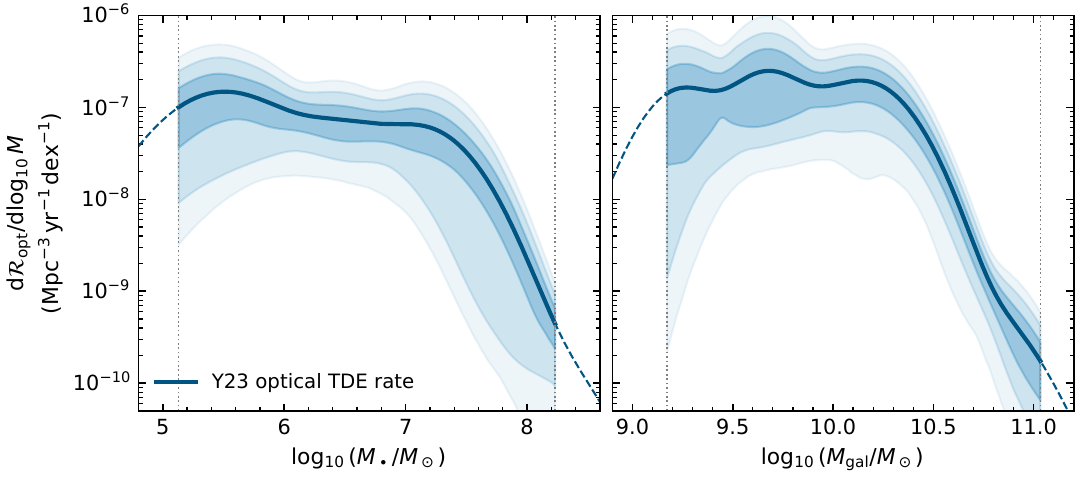}
    \caption{Volumetric rate of optically selected TDEs per dex in black hole mass (left) and host galaxy stellar mass (right), computed from the 33 ZTF TDEs in Y23 \cite{Yao2023}. Solid lines show the rate with each event weighted by its inverse effective volume--time and smoothed by its mass uncertainty. 
    Shaded bands show the 1, 2, and 3$\sigma$ intervals from a Poisson bootstrap of the sample. 
    Dotted vertical lines mark the mass range spanned by the sample; dashed lines beyond it are kernel tails.}
    \label{fig:ztf_mass_rates}
\end{figure}

Figure~\ref{fig:ztf_mass_rates} shows the optical TDE rate as a function of $M_\bullet$ and $M_{\rm gal}$, with updated statistical uncertainties.\footnote{In Y23, the uncertainty of the kernel-smoothed rate was estimated from the $1\sigma$ Poisson limits \cite{Gehrels1986} of the unweighted number of events per dex, ${\rm d}N/{\rm d}\log M$. 
However, each event contributes to the rate with a weight $\propto 1/[\mathcal{V}_{\rm max}T_{\rm span}/(1+z)]$. 
Here, we instead use a Poisson bootstrap \cite{Hanley2006}: in each of $2\times10^5$ realizations, every event is assigned an independent Poisson(1) multiplicity that multiplies its entire weighted mass kernel. 
We retain the original selection weights and mass kernels and recompute the rate function in each realization. 
The revised $1\sigma$ intervals are generally wider than those in Y23.
}
Because neither $\Gamma_{\rm LC}f_{\rm TDE}$ nor the selection function of optical TDE surveys is yet known accurately as a function of mass, we refrain from formally inverting Equations~\ref{eq:tde_bhmf} and \ref{eq:tde_focc}. 
Qualitatively, the results suggest that:
\begin{itemize}
    \item The TDE rate per dex in $M_{\rm gal}$ remains roughly flat from $M_{\rm gal}\sim10^{10.3}\,M_\odot$ down to $10^{9.2}\,M_\odot$, the lowest host mass in the sample. The data favor an occupation fraction that does not decline substantially down to $M_{\rm gal}\sim10^{9.2}\,M_\odot$;
    \item The TDE rate per dex in $M_\bullet$ between $\sim10^{5.1}\,M_\odot$ (the lowest $M_\bullet$ in the sample) and $\sim 10^7$ follows $\propto M_{\rm BH}^{-1/4}$, whereas $\Gamma_{\rm LC,EHS}$ declines toward lower masses below the break at $M_{\rm b}\sim10^{6.4}\,M_\odot$. This implies that the (nuclear) BHMF likely increases from $\sim 10^6$ to $\sim10^{5.1}\,M_\odot$. 
\end{itemize}

These conclusions are subject to several uncertainties. 
First, the statistical uncertainties of the TDE rate  (Figure~\ref{fig:ztf_mass_rates}) and the shape of $\Gamma_{\rm LC,EHS}$ (Figure~\ref{fig:GammafTDE}) are not small. 
Second, the fraction of TDEs that produce bright optical emission may depend on $M_\bullet$ or $M_{\rm gal}$. 
Finally, TDEs from lower-mass black holes tend to be fainter (Figure~\ref{fig:Mgpeak_thalf}; Eq.~\ref{eq:Mbh_Lgpeak_thiswork}) and less likely to be detected. 
The $1/\mathcal{V}_{\rm max}$ weighting corrects for selection effects only for detected events. 
This likely causes the TDE rate at the low-mass end to be underestimated. 
Future work along these directions are needed to reduce these uncertainties.

\subsection{Off-nuclear TDEs} \label{subsec:off_nuclear}

\subsubsection{Origins and Early Rate Predictions}

Off-nuclear MBHs (those residing outside the centers of their host galaxies) can arise through several formation and displacement pathways. A pre-existing MBH may become off-nuclear through:
\begin{enumerate}
    \item long dynamical friction timescales during galaxy mergers that leave behind a stripped nucleus hosting MBHs \cite{Dosopoulou2017, Kelley2017},
    \item gravitational slingshot kicks during close triple interactions \cite{Hoffman2007, Ryu2018},
    \item gravitational wave recoil during MBH coalescence \cite{Blecha2016}.
\end{enumerate}
The MBHs involved in these processes may themselves originate from various seed formation pathways, such as runaway stellar collisions in dense star clusters \cite{PortegiesZwart2004, GonzalezPrieto2024, Sharma2025_cluster}. The demographics of these non-nuclear black holes provide key constraints on the mass assembly history of dark matter halos, the formation and evolution of IMBHs, and the rates of gravitational wave sources.

Observationally, the quest for offset MBHs via searching for offset and dual AGNs has been ongoing for decades \cite{Komossa2003, DeRosa2019}. However, AGN-based searches are limited to systems with sufficient gas supply and ongoing accretion activity. In contrast, TDEs provide a complementary approach by temporarily activating otherwise dormant MBHs. Of course, TDEs are also not an unbiased tracer of the off-nuclear MBH population, as they require a sufficient supply of stars in the loss cone and therefore preferentially probe MBHs embedded in dense stellar environments.

The rate of off-nuclear TDEs was predicted to be non-negligible well before their observational discoveries, in particular for channel (3).
Komossa \& Merritt \cite{Komossa2008_tde} first computed that the TDE rate from recoiling MBHs is lower than, but comparable to, the rate from stationary nuclear MBHs. Later work by Stone \& Loeb \cite{Stone2012_offset} quantified this more realistically and found that TDE rate from recoiling black holes is $\sim 1$\% of the nuclear TDE rate, with most events arising from stars bound to the recoiling MBH (but see \cite{Li2012}). N-body simulations further demonstrated that recoiling MBHs can retain compact stellar cusps over Gyr timescales \cite{OLeary2012}. During hierarchical galaxy assembly, such recoiling systems from progenitor galaxies may be deposited into the halo of larger galaxies, where the recoiling MBHs can remain off-nuclear while retaining a long-lived reservoir of bound stars that can continue to fuel TDEs.

In the context of merger-driven off-nuclear MBHs, Liu \& Chen showed that during major galaxy mergers, dual MBHs can experience enhanced loss-cone feeding due to tidal perturbations from the companion galaxy and chaotic stellar dynamics, leading to substantially elevated off-center TDE rates \cite{Liu2013}. Using the \texttt{ROMULUS} cosmological simulations, Ricarte et al. demonstrated that the long dynamical friction timescales of low-mass MBHs in minor mergers can leave a significant population of MBHs at off-nuclear locations, particularly for IMBHs \cite{Ricarte2021, Ricarte2021_tde}. However, the off-nuclear TDE rate for channel (1) was not presented until very recently (see \S\ref{subsubsec:offtde_now}).

\subsubsection{The Known Sample}

The idea that a star can be tidally disrupted by an MBH outside a galaxy nucleus predates the discovery of a secure example. The hyperluminous X-ray source ESO\,243-49 HLX-1, located $\approx3.3$\,kpc from the nucleus of an edge-on early-type galaxy, reaches $L_X\sim10^{42}\,{\rm erg\,s^{-1}}$ and requires an IMBH accretor \cite{Farrell2009}. 
Its quasi-periodic outbursts, initially recurring every $\sim$1\,yr, were soon interpreted as enhanced mass transfer from a star tidally stripped at each pericenter passage of an eccentric orbit \cite{Lasota2011, Godet2014}, i.e., what would now be called a repeating partial TDE \cite{Yu2026}. At the time, only a handful of TDEs were known and repeating partial TDEs had not yet been established as a class, so HLX-1 was discussed mainly in the context of ultraluminous X-ray sources rather than as a TDE.

The source most commonly regarded as the first promising off-nuclear TDE candidate is 3XMM\,J2150$-$05 \cite{Lin2018_3XMMJ2150}. It lies in the outskirts of an early-type galaxy, coincident with a stellar component of $\sim10^{7}\,M_\odot$, and shows a very soft thermal X-ray spectrum together with a decline consistent with $t^{-5/3}$ over many years. However, the counterpart lacks a spectroscopic redshift, so its association with the parent galaxy rests on positional coincidence.

The first unambiguous off-nuclear TDE is EP240222a \cite{Jin2025}. Discovered in real time by EP, it received prompt optical spectroscopy that classified it as a TDE-H+He and placed it at the redshift of an elliptical galaxy in whose halo it lies.

Wide field time domain surveys have since added more examples. 
TDE\,2024tvd was flagged by its $\sim1^{\prime\prime}$ offset in ZTF astrometry and its outlying position in the $L_{\rm opt,peak}$--$M_\bullet$ relation; HST imaging then confirmed a projected offset of only 0.8\,kpc \cite{Yao2025_24tvd}.
It was followed by TDE\,2025abcr \cite{Stein2026} and TDE\,2023mfm, the latter found in a systematic astrometric search of ZTF TDEs \cite{Stein2026, Li2026_23mfm, Sfaradi2026}. 
Most recently, AT\,2024dky was identified as a promising candidate in a retrospective search of ZTF data \cite{Yao2027_24dky}.

Table~\ref{tab:off-nuclear_tde} summarizes the basic properties of the four unambiguous events, three very promising candidates, and two likely candidates. The two candidates share some of these properties but lack multi-wavelength coverage or physical modeling that strongly support a TDE nature. 
These are NGC\,6099\,HLX-1, a soft hyperluminous X-ray source in the halo of an elliptical galaxy \cite{Chang2025_NGC6099}; and 1eRASS\,J1421, an X-ray flare with a single-band optical counterpart $\approx20$\,kpc from an interacting pair of galaxies \cite{Grotova2025}.

\begin{landscape}
\begin{table}
\begin{threeparttable}
    \caption{Properties of off-nuclear$^\dagger$ TDEs and candidates.
    \label{tab:off-nuclear_tde}}
    \begin{tabular}{ccccccc}
        \toprule
        Name & $z$ & Offset$^{\flat}$ & Parent galaxy mass$^{\natural}$
        & Stellar component mass$^\ddagger$ 
        & TDE MBH mass$^{\sharp}$& References \\
        
        & & ($^{\prime\prime}$; kpc)
        & $\log_{10}(M_{\rm gal}/M_\odot)$
        & $\log_{10}(M_{\rm cluster/satellite}/M_\odot)$
        & $\log_{10}(M_\bullet/M_\odot)$ & \\
        \midrule
        
        EP240222a
        & 0.0328 & 53.1; 34.7
        & $11.08\pm0.05$
        & $\sim 7$
        & $\sim 5$
        & \cite{Jin2025}\\

        TDE\,2024tvd
        & 0.0449 & 0.92; 0.81
        & $10.94\pm0.07$
        & $<7.6$
        & $6.0\pm0.2$
        & \cite{Yao2025_24tvd, Guolo2026_24tvd}\\

        TDE\,2025abcr
        & 0.0498 & 9.5; 9.3
        & $11.19\pm0.04$
        & $<7.4$
        & $5.68\pm0.68$
        & \cite{Stein2026}\\

        TDE\,2023mfm
        & 0.087 & 0.66; 1.08
        & $10.88\pm0.08$
        & $\sim 7$--8
        & $6.61\pm0.67$
        & \cite{Stein2026, Li2026_23mfm, Sfaradi2026}\\
        \midrule
        
        ESO\,243-49 HLX-1
        & 0.0223 & 7.3; 3.3
        & $10.76\pm0.06$
        & $\sim 5$--6
        & 3.8--5.3
        & \cite{Farrell2009, Farrell2014, Straub2014, Yu2026}\\

        3XMM\,J2150-05
        & 0.0553 & 11.6; 12.5
        & $10.81\pm0.07$
        & $\sim 7$
        & $\sim 4.3$
        & \cite{Lin2018_3XMMJ2150, Wen2021, Guolo2025_sed_sample}\\

        AT\,2024dky
        & 0.0592 & 3.72; 4.26
        & $11.10\pm0.05$
        & $<7.7$
        & $5.16 \pm 0.80$
        & \cite{Yao2027_24dky}\\
        \midrule
        
        NGC\,6099 HLX-1
        & 0.0304 & 18.3; 11.1
        & $11.38\pm0.02$
        & 4.6--7.3
        & $\sim3$--4
        & \cite{Chang2025_NGC6099}\\

        1eRASS\,J1421$^{\diamond}$
        & 0.0559 & 18.2; 19.8
        & $11.31\pm0.02$
        & ---
        & ---
        & \cite{Grotova2025}\\

        \bottomrule
    \end{tabular}

\begin{tablenotes}
    \item From top to bottom are four unambiguous events,
    three very promising candidates, and two likely candidates.

    \item $^\dagger$ Here, ``off-nuclear'' denotes a position
    spatially distinct from the center of an apparent galaxy. We classify a stellar system as an apparent galaxy if it
    is spatially resolved or has an inferred total stellar mass
    of $\gtrsim10^8\,M_\odot$.
    Identifying an event as off-nuclear therefore depends on
    its distance and the angular resolution of the observations.
    In the minor merger framework, this definition may be
    broadened to include events displaced from the center of
    the most massive galaxy in a dark matter halo
    (see \S\ref{subsubsec:offtde_now}).

    \item $^{\flat}$ Offsets are projected separations from
    the parent galaxy center. Physical separations assume
    a flat $\Lambda$CDM cosmology with
    $H_0=70\,{\rm km\,s^{-1}\,Mpc^{-1}}$ and $\Omega_{\rm m}=0.3$.

    \item $^{\natural}$ Parent galaxy stellar masses are
    estimated by population synthesis modeling of archival
    photometry using the method adopted in
    \cite{Yao2027_24dky}.

    \item $^\ddagger$ The stellar component refers to the star
    cluster or stripped nucleus surrounding the off-nuclear MBH.

    \item $^{\sharp}$ We prioritize MBH mass estimates from thermal X-ray spectral modeling, followed by late-time optical plateau luminosities and then peak optical luminosities (see \S\ref{subsec:Mbh_mass}).
    For events with well-detected thermal X-ray emission, we adopt MBH masses inferred from relativistic disk spectral modeling with \texttt{kerrSED} \cite{Guolo2025_14li_hlx1}, \texttt{slimd} \cite{Wen2022}, or \texttt{slimbh} \cite{Sadowski2011}, except for NGC\,6099 HLX-1, for which only a \texttt{diskbb}-based mass estimate is available.
    Among the remaining events, we use the late-time optical plateau luminosity when measured (AT\,2024dky).
    Otherwise, when the optical peak is resolved (TDE\,2025abcr and TDE\,2023mfm), we estimate $M_\bullet$ from $L_{g,\rm peak}$ using Equation~\ref{eq:Mbh_Lgpeak_thiswork}.

    \item $^{\diamond}$ For 1eRASS\,J1421, we adopt the galaxy $\approx 18^{\prime\prime}$ from the optical transient as the parent; its redshift is from 6dFGS \cite{Jones2009}. It belongs to an apparently interacting pair: the other galaxy lies $\approx 11^{\prime\prime}$ from the parent and $\approx 25^{\prime\prime}$ from the transient.
\end{tablenotes}
\end{threeparttable}
\end{table}
\end{landscape}

Note that while some studies have proposed luminous fast blue optical transients (LFBOTs) as candidate TDEs powered by IMBHs, this hypothesis faces several challenges (as reviewed by \cite{Ho2026}). Therefore, we do not count LFBOTs (and other peculiar sources) as candidate TDEs here.

\subsubsection{A Merger Origin as the Dominant Channel} \label{subsubsec:offtde_now}

\begin{figure}[htbp!]
    \centering
    \includegraphics[width=\columnwidth]{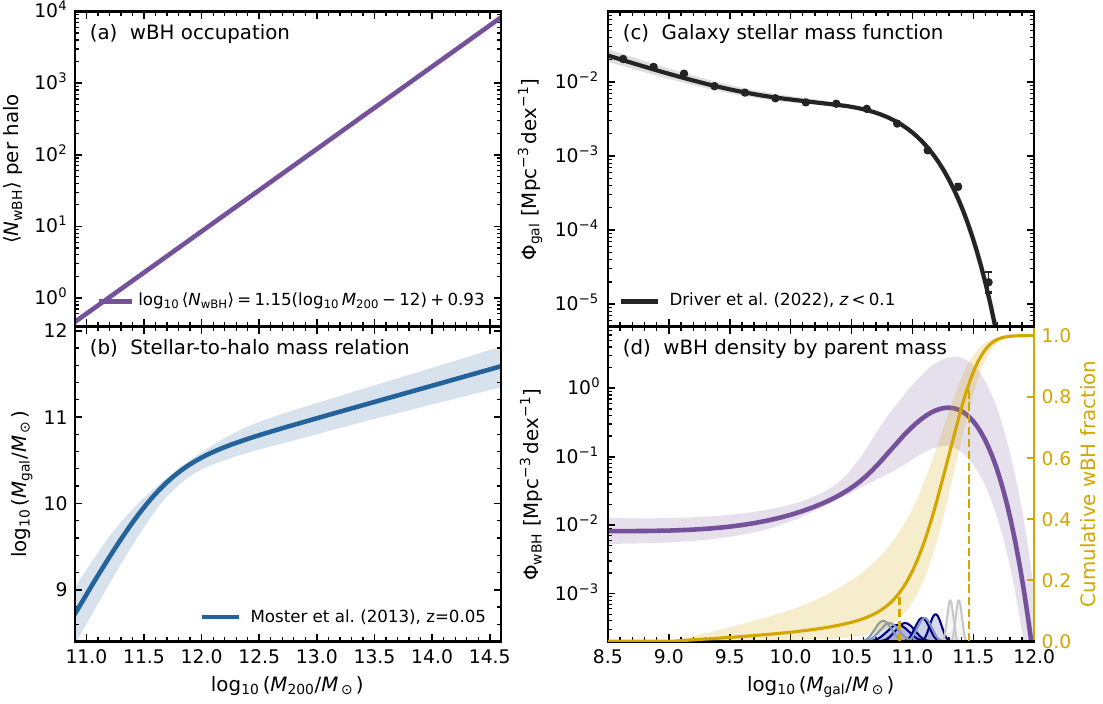}
    \caption{Predicted abundance of wBHs.
(a) Mean number of wBHs per halo from \texttt{ROMULUS} \cite{Ricarte2021} at $z=0.05$, offset from halo center by $>0.7$\,kpc.
(b) Stellar-to-halo mass relation at $z=0.05$ \cite{Moster2013}.
(c) Total galaxy stellar mass function at $z<0.1$ \cite{Driver2022}.
(d) The resulting occupation-weighted number density, $\Phi_{\rm wBH}=\Phi_{\rm gal}\langle N_{\rm wBH}\rangle$ (purple), and its cumulative fraction above $M_{\rm gal}=10^9\,M_\odot$ (yellow; right axis).
Yellow dashed lines mark the 16th and 84th percentiles of the predicted distribution.
Shaded bands show approximate 68\% intervals propagated from the published marginal parameter uncertainties in the stellar-to-halo mass relation and galaxy mass function.
Small Gaussian kernels show our parent-galaxy mass estimates, with widths given by their statistical uncertainties (see Table~\ref{tab:off-nuclear_tde}).
Navy, light navy, and light gray distinguish the four unambiguous events, three very promising candidates, and two likely candidates, respectively.
\label{fig:wanderer_host_mass}}
\end{figure}

The known off-nuclear TDE population is consistent with an origin in stripped nuclei deposited by minor galaxy mergers
\cite{Yao2025_24tvd, Guolo2027_wbh}.
Following the method of \cite{Guolo2027_wbh}, we combine the wandering black hole (wBH) occupation relation, stellar-to-halo mass relation, and galaxy stellar mass function to predict the distribution of wBHs by parent-galaxy stellar mass (Figure~\ref{fig:wanderer_host_mass}).
The observed preference for massive parent galaxies broadly agrees with this prediction, supporting minor mergers as a dominant channel.

Rom \& Quataert \cite{Rom2027} recently quantified the TDE rates expected from the minor merger channel, accounting for satellite inspiral, tidal stripping, loss-cone refilling, and stellar depletion.
Their model predicts that events at offsets $\lesssim10$\,kpc can constitute a few percent of all TDEs, while the total TDE rate in satellite galaxies can reach a few tenths of that in central galaxies.
In this framework, galaxy-scale off-nuclear TDEs and TDEs at the nuclei of distinct satellite galaxies trace different stages of the same merger-driven population and should be studied together.
The latter are nuclear relative to their own galaxies but off-center relative to the central galaxy of the common dark matter halo.

We note that the distinction between off-nuclear TDEs and TDEs in satellite galaxies depends on the adopted definition of a galaxy.
The stellar-mass threshold of $10^8\,M_\odot$ used in Table~\ref{tab:off-nuclear_tde} is somewhat arbitrary.
Raising this threshold to $10^{8.5}\,M_\odot$ would broaden the sample to include WINGS\,J1348+26 in Abell 1795 \cite{Donato2014, Maksym2013, Maksym2014} and 3XMM\,J1417+52 \cite{Lin2016}. 
Interestingly, all currently known TDEs associated with stellar systems below this higher mass threshold appear to reside in satellites rather than central galaxies. 
This pattern further motivates connecting TDE rates in low-mass stellar systems (field vs satellite) and the assembly histories of their parent dark matter halos.

\section{Summary and the Future} \label{sec:future}

Large systematically selected TDE samples from time-domain surveys have illuminated the underlying black hole demographics. Future progress demands extending TDE searches beyond galactic nuclei to probe off-nuclear and hostless locations, as well as systems in dwarf galaxies. Classical filtering schemes \cite{vanVelzen2021, Hammerstein2023, Yao2023} and machine learning classifiers \cite{Gomez2023, Sheng2024, Stein2024, Zheng2026} have proven effective but must evolve to synthesize information from multiple time-domain surveys and leverage contextual data from multi-wavelength archival catalogs. 

While relativistic disk evolution models can reproduce many of the observed X-ray and late-time UV/optical properties of TDEs, the physical origin of early-time UV/optical emission remains a fundamental puzzle. 
Recent advances in general-relativistic (magneto)hydrodynamic simulations now enable self-consistent modeling from initial stellar disruption through debris fallback. Extending these simulations across broader parameter space (black hole mass, spin, stellar type, impact parameter) and developing post-processing frameworks to predict multi-wavelength observables will be critical for resolving this crisis. Observationally, rapid TDE identification and coordinated multi-wavelength follow-up are essential for capturing the crucial early evolution that constrains disk formation mechanisms.

The Vera Rubin Observatory's Legacy Survey of Space and Time (LSST) has completed the first light in June 2025 and will begin a 10-year time domain survey soon. Its nightly alert stream will exceed $10^7$ (an order of magnitude beyond ZTF) and enable the discovery of thousands of TDEs per year \cite{Bricman2020ApJ} --- vs. $\sim300$ known TDEs today. UV/optical surveys have not discovered nuclear TDEs in field dwarf galaxies with stellar masses $M_{\rm gal} \leq 10^9\,M_\odot$. Rubin will access this regime because substantially more dwarf galaxies will be detected in its reference images, and because TDEs powered by lower-mass black holes generally exhibit lower peak optical luminosities that require Rubin's greater depth (Figure \ref{fig:Mgpeak_thalf}). Rubin's finer pixel sampling (0.2$^{\prime\prime}$ pixels vs. ZTF's 1$^{\prime\prime}$ pixels), combined with advanced image modeling techniques such as \texttt{scarlet2} \cite{Ward2025}, will enable robust identification of off-nuclear TDEs with sub-arcsecond separations. 
This is particularly crucial for detecting recoiling black holes from gravitational wave kicks or slingshot ejections, which produce minimal projected offsets. Rubin's $u$-band observations will be essential for photometric TDE selection, particularly at early times. 

EP is opening a new discovery window in rare types of TDEs, such as those powered by IMBHs and associated with jets. Looking ahead, space-based UV missions will further energize TDE science, with ULTRASAT providing high-cadence NUV imaging \cite{Shvartzvald2024} and UVEX enabling rapid UV spectroscopic follow-up \cite{Kulkarni2021}, together offering unprecedented access to the earliest phases of stellar disruption.

\vspace{10pt}
YY, AM, XH, and LD thank the International Space Science Institute (ISSI), Beijing, for support during this project.



\bibliographystyle{JHEP} 
\bibliography{combined}

\end{document}